\documentclass[a4paper,12pt]{article}

\usepackage[utf8]{inputenc}
\usepackage[T1]{fontenc}
\usepackage[english]{babel}
\usepackage{tgtermes}

\usepackage{verbatim}
\usepackage[margin=25mm]{geometry}
\usepackage{graphicx}
\usepackage{indentfirst}
\usepackage{titlesec}
\usepackage{tocloft}
\usepackage{pdfpages}
\usepackage{amssymb, amsmath, amsthm, stmaryrd, esint, mathrsfs, mathdots, dsfont, bigints, cancel}
\numberwithin{equation}{section}
\usepackage{scalerel, relsize}
\usepackage{fancybox, shadow, color, xparse}

\usepackage[bookmarks=true]{hyperref}

\newtheorem{theorem}{Theorem}[section]

\newtheorem{lemma}{Lemma}[section]
\newtheorem{proposition}{Proposition}[section]

\newtheorem{remark}{Remark}[section]

\DeclareMathOperator{\dom}{Dom}

\DeclareMathOperator{\ess}{ess}

\DeclareMathOperator{\essinf}{ess\,inf}

\DeclareMathOperator{\supp}{supp}
\DeclareMathOperator{\dist}{dist}

\DeclareMathOperator{\Leb}{Leb-}

\title{Lower Bounds for the Quantum Dynamics of Matrix-Valued Jacobi Operators}

\author{Bernardo Leal de Oliveira \\ Silas Luiz de Carvalho \\ Universidade Federal de Minas Gerais}

\begin{document}
	
	\maketitle
	
	\textbf{Abstract.} We establish lower bounds on quantum transport for matrix-valued Jacobi operators on $\ell^2(\mathbb{N},\mathbb{C}^l)$ with uniformly bounded off-diagonal coefficients and uniformly bounded inverses, allowing polynomially growing matrix potentials. Extending the transfer-matrix approach of Germinet, Kiselev, and Tcheremchantsev to the matrix-valued setting, we obtain lower bounds on Laplace p-moments in terms of energy integrals involving inverse powers of transfer-matrix norms. We apply these results to sparse matrix-valued Jacobi operators, considering both bounded and unbounded potentials. In the bounded case, we establish maximal lower transport exponents in the infinite-moment limit for energies in $(-2,2)$. For a class of unbounded sparse operators satisfying a logarithmic averaged growth condition on the potential, we obtain maximal upper transport exponents on compact intervals contained in $(-2,2)$. Furthermore, we prove that $[-2,2]$ is contained in the essential spectrum of sparse matrix-valued Jacobi operators whenever the gaps between consecutive perturbation sites tend to infinity.
	
	\section{Introduction}
	
	Transfer matrices have played a central role in the spectral analysis of one-dimensional disordered systems since the early studies of Anderson localization in the 1970s. In the discrete setting, the eigenvalue equation can be expressed as a recurrence relation, allowing spectral properties to be investigated through products of transfer matrices. This framework was further developed by Kotani and Simon \cite{kotani-simon} for matrix-valued Schrödinger operators and by Oliveira and Carvalho \cite{fabricioSilasB} for matrix-valued Jacobi operators. From a dynamical perspective, Germinet, Kiselev, and Tcheremchantsev \cite{GKT} established lower bounds on quantum transport for one-dimensional Schrödinger operators in terms of energy averages of inverse powers of transfer-matrix norms, thereby connecting the asymptotic behavior of transfer matrices to the spreading of wave packets.
	
	However, extending the results of \cite{GKT} to matrix-valued Jacobi operators requires additional considerations. In particular, the matrix coefficients need not commute, and the off-diagonal coefficients are allowed to depend on the lattice site. Moreover, the lower bound for the density of the absolutely continuous part of the spectral measure of the truncated operator must hold uniformly with respect to the internal direction of the initial state, while the spectral-measure approximation must account for differences in both diagonal and off-diagonal coefficients. Once these adaptations are established, the dynamical lower bounds follow the transport-integral approach of \cite{GKT}.
		
	Motivated by these developments, we study matrix-valued Jacobi operators on $\ell^2(\mathbb{N},\mathbb{C}^l)$. These operators describe effective discrete Hamiltonians in which $V_n$ represents the local potential, $D_n$ governs nearest-neighbor hopping, and $\mathbb{C}^l$ accounts for internal degrees of freedom, such as spin states, atomic orbitals, or transverse modes. Following the approach of \cite{GKT}, we establish lower bounds on quantum dynamics in terms of the inverse norm of the global transfer matrix $\Phi(z,n,m)$ and apply our results to sparse matrix-valued Jacobi operators. Throughout, $\mathbb{N}=\{1,2,3,\ldots\}$, while the index $0$ is used only as a formal boundary index in the recurrence relation and boundary conditions.
	
	The paper is organized as follows. Section 2 introduces the dynamical quantities and transport exponents associated with matrix-valued Jacobi operators. In Section 3, we establish spectral measure estimates and derive lower bounds on quantum transport. Finally, Section 4 is devoted to applications to sparse matrix-valued Jacobi operators, including results on the essential spectrum and quantum dynamics for bounded and possibly unbounded potentials.
	
	\subsection{Hilbert Space}
	
	Firstly, let us consider the following complete orthonormal basis $\{\mathbf{e}_{n,j}:n\in\mathbb{N},1\leq j\leq l\}$ for the Hilbert space $\ell^2(\mathbb{N},\mathbb{C}^l)$ where $\{e_1,\ldots,e_l\}$ is the canonical orthonormal basis of $\mathbb{C}^l$. For $\mathbf{u},\mathbf{v}\in\ell^2(\mathbb{N},\mathbb{C}^l)$, one defines the inner product in $\ell^2(\mathbb{N},\mathbb{C}^l)$ by $$\langle\mathbf{u},\mathbf{v}\rangle_{\ell^2(\mathbb{N},\mathbb{C}^l)}:=\sum_{n\in\mathbb{N}}\sum_{j=1}^l\sum_{m\in\mathbb{N}}\sum_{k=1}^l\overline{\mathbf{u}_{n,j}}\mathbf{v}_{m,k}\langle\mathbf{e}_{n,j},\mathbf{e}_{m,k}\rangle_{\ell^2(\mathbb{N},\mathbb{C}^l)},$$ where $\mathbf{u}=\underset{n\in\mathbb{N}}{\sum}\,\underset{j=1}{\overset{l}{\sum}}\mathbf{u}_{n,j}\mathbf{e}_{n,j}$ and $\mathbf{v}=\underset{m\in\mathbb{N}}{\sum}\,\underset{k=1}{\overset{l}{\sum}}\mathbf{v}_{m,k}\mathbf{e}_{m,k}$ are such that $\mathbf{u}_{n,j},\mathbf{v}_{m,k}\in\mathbb{C}$ for each $j,k\in\{1,\ldots,l\}$ and each $m,n\in\mathbb{N}$. Since $\{\mathbf{e}_{n,j}:n\in\mathbb{N},1\leq j\leq l\}$ is an orthonormal set, one gets, for each $j,k\in\{1,\ldots,l\}$ and each $m,n\in\mathbb{N}$, $$\delta_{j,k}^{n,m}=\langle\mathbf{e}_{n,j},\mathbf{e}_{m,k}\rangle_{\ell^2(\mathbb{N},\mathbb{C}^l)},$$ hence, $$\langle\mathbf{u},\mathbf{v}\rangle_{\ell^2(\mathbb{N},\mathbb{C}^l)}=\sum_{n\in\mathbb{N}}\sum_{j=1}^l\overline{\mathbf{u}_{n,j}}\mathbf{v}_{n,j}.$$
	
	For our purposes, it is also natural to consider the Hilbert space $\ell^2(\mathbb{N})\otimes\mathbb{C}^l$. It is well known that the spaces $\ell^2(\mathbb{N},\mathbb{C}^l)$ and $\ell^2(\mathbb{N})\otimes\mathbb{C}^l$ are isometrically isomorphic. Then, we will sometimes write $\delta_j(n):=\delta_n\otimes e_j:=\delta(n)\otimes e_j$ if there is no danger of confusion. By an abuse of notation, we write $\delta(n)\otimes e_j=\mathbf{e}_{n,j}$ instead of $\delta(n)\otimes e_j\cong\mathbf{e}_{n,j}$. For a vector $\zeta\in\mathbb{C}^l$ and $n\in\mathbb{N}$ fixed, one has $$\delta(n)\otimes\zeta=\left(\mathds{O}_l,\cdots,\mathds{O}_l,\zeta,\mathds{O}_l,\cdots\right),$$ where, by the properties of the tensor product, $$\delta(n)\otimes\zeta=\delta(n)\otimes\sum_{j=1}^l\zeta_je_j=\sum_{j=1}^l\zeta_j\delta(n)\otimes e_j=\sum_{j=1}^l\zeta_j\delta_j(n)=\sum_{j=1}^l\zeta_j\mathbf{e}_{n,j},$$ with $\zeta_j\in\mathbb{C}$ for each $j\in\{1,\ldots,l\}$. We sometimes write $\delta_\zeta(n):=\delta_n\otimes\zeta:=\delta(n)\otimes\zeta$ if there is no danger of confusion. For each vector $\mathbf{u}\in\ell^2(\mathbb{N},\mathbb{C}^l)$, one has $$\mathbf{u}=\sum_{n\in\mathbb{N}}\sum_{j=1}^l\mathbf{u}_{n,j}\mathbf{e}_{n,j}=\sum_{n\in\mathbb{N}}\sum_{j=1}^l\mathbf{u}_{n,j}\delta(n)\otimes e_j=\sum_{n\in\mathbb{N}}\sum_{j=1}^l\mathbf{u}_{n,j}\delta_j(n).$$
	
	\subsection{Matrix-Valued Jacobi Operator}
	
	The \textbf{formal matrix-valued Jacobi equation} is by definition $$D_{n-1}\mathbf{u}_{n-1}+V_n\mathbf{u}_n+D_n\mathbf{u}_{n+1}=z\mathbf{u}_n,$$ where $\mathbf{u}\in\left(\mathbb{C}^l\right)^\mathbb{N}$ is a formal solution supplemented by an auxiliary value $\mathbf{u}_0\in\mathbb{C}^l$.
	
	The \textbf{matrix-valued Jacobi operator}, $J:\dom(J)\sqsubseteq\ell^2(\mathbb{N},\mathbb{C}^l)\to\ell^2(\mathbb{N},\mathbb{C}^l)$, is defined by the law
	\begin{equation}\label{jacobiOperator}
		(J\mathbf{u})_n:=D_{n-1}\mathbf{u}_{n-1}+V_n\mathbf{u}_n+D_n\mathbf{u}_{n+1},\qquad n\in\mathbb{N},
	\end{equation}
	where $\{D_n\}_{n\in\mathbb{N}}$ and $\{V_n\}_{n\in\mathbb{N}}$ are sequences of self-adjoint matrices in $M_{l,l}(\mathbb{R})$ (the space of $l\times l$ real matrices) such that, for each $n\in\mathbb{N}$, $D_n$ is nonsingular (see \cite{MJ} for a more general definition). We also fix a nonsingular self-adjoint matrix $D_0\in M_{l,l}(\mathbb{R})$, which will be used only in the auxiliary boundary formalism. Moreover, let us assume that the singular values of $D_n$, for each $n\in\mathbb{N}$, satisfy
	\begin{equation}\label{eq:Dn_condition}
		0<\inf_{n\in\mathbb{N}}s_l(D_n)\leq\sup_{n\in\mathbb{N}}s_1(D_n)<\infty;
	\end{equation}
	this means, in particular, that $\bigl\{\Vert D_n\Vert\bigr\}_{n\in\mathbb{N}}$ and $\bigl\{\Vert D_n^{-1}\Vert\bigr\}_{n\in\mathbb{N}}$ are uniformly bounded.
	
	\begin{remark}
		Throughout this paper we restrict ourselves to real symmetric matrix coefficients. This restriction is part of the mathematical framework adopted here; more general Hermitian matrix-valued Jacobi operators are not considered.
	\end{remark}
	
	Firstly, let $\mathcal{V}:\dom(\mathcal{V})\subset\ell^2(\mathbb{N},\mathbb{C}^l)\longrightarrow\ell^2(\mathbb{N},\mathbb{C}^l)$ be the diagonal operator defined by $$(\mathcal{V}\mathbf{u})_n:=V_n\mathbf{u}_n,$$ with domain $$\dom(\mathcal{V}):=\left\{\mathbf{u}\in\ell^2(\mathbb{N},\mathbb{C}^l):\{V_n\mathbf{u}_n\}_{n\in\mathbb{N}}\in\ell^2(\mathbb{N},\mathbb{C}^l)\right\}.$$ Equivalently, $$\dom(\mathcal{V})=\left\{\mathbf{u}\in\ell^2(\mathbb{N},\mathbb{C}^l):\sum_{n=1}^\infty\Vert V_n\mathbf{u}_n\Vert_{\mathbb{C}^l}^2<\infty\right\}.$$
	
	\begin{lemma}\label{lem:diagonal-V-self-adjoint}
		The operator $\mathcal{V}$ is self-adjoint on $\dom(\mathcal{V})$.
	\end{lemma}
	
	\begin{proof}
		See Lemma 1.1 in \cite{BernardoTese} for details.
	\end{proof}
	
	Now, we introduce the off-diagonal part of the Jacobi operator. Let $\mathcal{D}:\ell^2(\mathbb{N},\mathbb{C}^l)\to\ell^2(\mathbb{N},\mathbb{C}^l)$ be the off-diagonal operator defined by $$(\mathcal{D}\mathbf{u})_n:=D_n\mathbf{u}_{n+1}.$$
	
	\begin{lemma}\label{lem:off-diagonal-bounded}
		The operator $\mathcal{D}$ is bounded and satisfies $$\Vert\mathcal{D}\Vert\leq\sup_{n\in\mathbb{N}}\Vert D_n\Vert.$$ Its adjoint is given by $$(\mathcal{D}^*\mathbf{u})_n=\begin{cases}0,&n=1\\ D_{n-1}\mathbf{u}_{n-1},&n\geq2.\end{cases}$$ Consequently, $$\mathcal{T}:=\mathcal{D}+\mathcal{D}^*$$ is a bounded self-adjoint operator satisfying $$\Vert\mathcal{T}\Vert\leq2\sup_{n\in\mathbb{N}}\Vert D_n\Vert.$$
	\end{lemma}
	
	\begin{proof}
		See Lemma 1.2 in \cite{BernardoTese} for details.
	\end{proof}
	
	Now, define the Dirichlet half-line realization by $$J_\mathfrak{D}:=\mathcal{V}+\mathcal{T}$$ with $$\dom(J_\mathfrak{D}):=\dom(\mathcal{V}).$$
	
	\begin{proposition}\label{pro:Dirichlet-self-adjoint}
		The operator $J_\mathfrak{D}$ is self-adjoint on $$\dom(J_\mathfrak{D})=\dom(\mathcal{V}).$$ Its action is given by $$(J_\mathfrak{D}\mathbf{u})_n=\begin{cases}V_1\mathbf{u}_1+D_1\mathbf{u}_2,&n=1,\\ D_{n-1}\mathbf{u}_{n-1}+V_n\mathbf{u}_n+D_n\mathbf{u}_{n+1},&n\geq2.\end{cases}$$
	\end{proposition}
	
	\begin{proof}
		See Proposition 1.3 in \cite{BernardoTese} for details.
	\end{proof}
	
	Then, one has
	\begin{equation}\label{fabricioSilas2.8}
		J_\mathfrak{D}=\begin{bmatrix}V_1 & D_1 & \mathds{O}_{l\times l} & \mathds{O}_{l\times l} & \cdots\\ D_1 & V_2 & D_2 & \mathds{O}_{l\times l} & \cdots\\ \mathds{O}_{l\times l} & D_2 & V_3 & D_3 & \cdots\\ \mathds{O}_{l\times l} & \mathds{O}_{l\times l} & D_3 & V_4 & \cdots\\ \vdots & \vdots & \vdots & \vdots & \ddots\end{bmatrix}.
	\end{equation}
	Throughout the remainder of this paper, we consider only the Dirichlet realization $J=J_\mathfrak{D}$, whose action at $n=1$ is represented using the auxiliary boundary value $\mathbf{u}_0=0$.
	
	\subsection{Definitions and Auxiliary Results}
	
	Now, for each $z\in\mathbb{C}$, the \textbf{Dirichlet fundamental solution} $$\{\mathbf{u}_\mathfrak{D}(z,n,0)\}_{n\geq0}\qquad\text{where}\qquad\mathbf{u}_\mathfrak{D}(z,n,0)\in M_{l,l}(\mathbb{C}),$$ is the unique formal matrix-valued solution satisfying
	\begin{equation}\label{Dirichlet_condition}
		\mathbf{u}_\mathfrak{D}(z,0,0)=\mathds{O}_{l\times l}\qquad\text{and}\qquad\mathbf{u}_\mathfrak{D}(z,1,0)=\mathds{1}_{l\times l}.
	\end{equation}
	Likewise, for each $z\in\mathbb{C}$, the \textbf{Neumann fundamental solution}\footnote{Here the term Neumann refers only to the canonical second fundamental solution and not to a self-adjoint realization considered in this work.} $$\{\mathbf{u}_\mathfrak{N}(z,n,0)\}_{n\geq0}\qquad\text{where}\qquad\mathbf{u}_\mathfrak{N}(z,n,0)\in M_{l,l}(\mathbb{C}),$$ is the unique formal matrix-valued solution satisfying
	\begin{equation}\label{Neumann_condition}
		\mathbf{u}_\mathfrak{N}(z,0,0)=\mathds{1}_{l\times l}\qquad\text{and}\qquad\mathbf{u}_\mathfrak{N}(z,1,0)=\mathds{O}_{l\times l}.
	\end{equation}
	
	\begin{remark}
		In what follows, the auxiliary boundary reference index is fixed at $m=0$. Accordingly, we omit the third argument and write $$\mathbf{u}_\mathfrak{D}(z,n,0)=\mathbf{u}_\mathfrak{D}(z,n)$$ and $$\mathbf{u}_\mathfrak{N}(z,n,0)=\mathbf{u}_\mathfrak{N}(z,n).$$ The index $0$ is an auxiliary boundary index and not a physical site of the Hilbert space $\ell^2(\mathbb{N},\mathbb{C}^l)$.
	\end{remark}
	
	\begin{proposition}[\textbf{Green's Formula}]
		Let $\mathbf{u}:=\{\mathbf{u}_n\}_{n\geq0}$ and $\mathbf{v}:=\{\mathbf{v}_n\}_{n\geq0}$ be two formal solutions of the Jacobi second-order recurrence equation at the same spectral parameter $z\in\mathbb{C}$. Then, for each $n,m\in\mathbb{N}$ with $n>m$, one has
		\begin{equation}\label{FORGRE}
			\sum_{j=m}^n\biggl(\left\langle\overline{(J\mathbf{u})_j},\mathbf{v}_j\right\rangle_{\mathbb{C}^l}-\left\langle\overline{(J\mathbf{v})_j},\mathbf{u}_j\right\rangle_{\mathbb{C}^l}\biggr)=W_{n+1}(\mathbf{u},\mathbf{v})-W_m(\mathbf{u},\mathbf{v}),
		\end{equation}
		where $W$ is the Wronskian, given by
		\begin{equation}\label{eq:wronskiano}
			W_n(\mathbf{u},\mathbf{v}):=\langle D_{n-1}\overline{\mathbf{u}_n},\mathbf{v}_{n-1}\rangle_{\mathbb{C}^l}-\langle D_{n-1}\overline{\mathbf{v}_n},\mathbf{u}_{n-1}\rangle_{\mathbb{C}^l}.
		\end{equation}
	\end{proposition}
	
	\begin{proof}
		See Proposition 2.3 in \cite{fabricioTese} for details.
	\end{proof}
	
	When $\mathbf{u}_n,\mathbf{v}_n$ are represented by column vectors, the Wronskian may be written as $$W_n(\mathbf{u},\mathbf{v})=\mathbf{u}_n^tD_{n-1}\mathbf{v}_{n-1}-\mathbf{v}_n^tD_{n-1}\mathbf{u}_{n-1}.$$
	
	Now, if $\{\mathbf{u}_n\}_{n\in\mathbb{N}}$ and $\{\mathbf{v}_n\}_{n\in\mathbb{N}}$ are two formal solutions of the Jacobi second-order recurrence equation such that $J\mathbf{u}=z\mathbf{u}$ and $J\mathbf{v}=z\mathbf{v}$ for some $z\in\mathbb{C}$, then the Wronskian $W_n(\mathbf{u},\mathbf{v})$ is constant. Namely, by applying Green's formula \eqref{FORGRE} to $\mathbf{u}$ and $\mathbf{v}$, one gets $$\sum_{j=m}^n\biggl(\left\langle\overline{(J\mathbf{u})_j},\mathbf{v}_j\right\rangle_{\mathbb{C}^l}-\left\langle\overline{(J\mathbf{v})_j},\mathbf{u}_j\right\rangle_{\mathbb{C}^l}\biggr)=\sum_{j=m}^n\Bigl(\bigl\langle\overline{z\mathbf{u}_j},\mathbf{v}_j\bigr\rangle_{\mathbb{C}^l}-\bigl\langle\overline{z\mathbf{v}_j},\mathbf{u}_j\bigr\rangle_{\mathbb{C}^l}\Bigr)=0.$$ Therefore, $$W_{n+1}(\mathbf{u},\mathbf{v})-W_m(\mathbf{u},\mathbf{v})=0.$$
	
	Next, in the matrix-valued case, the space of formal solutions has dimension $2l$. The equation is said to be in the \textbf{limit-point case} at $+\infty$ when, for $z\in\mathbb{C}\setminus\mathbb{R}$, the space of square-summable solutions has dimension exactly $l$. For each $z\in\mathbb{C}\setminus\mathbb{R}$, the set of solutions (of class $\ell^2$) to the eigenvalue equation is denoted by\footnote{In the definition of $\mathcal{J}(z)$, $J\mathbf{u}=z\mathbf{u}$ is understood as the corresponding formal Jacobi recurrence.} $$\mathcal{J}(z):=\Bigl\{\mathbf{u}\in(\mathbb{C}^l)^\mathbb{N}:J\mathbf{u}=z\mathbf{u},\,\mathbf{u}\in\ell^2(\mathbb{N},\mathbb{C}^l)\Bigr\}.$$ Here, as before, $\mathbf{u}_0$ is only an auxiliary boundary value and is not a coordinate of an element of $\ell^2(\mathbb{N},\mathbb{C}^l)$.
	
	\begin{proposition}\label{fabricioSilas-Proposition2.4}
		Assume that $$\sum_{n=0}^\infty\frac{1}{\Vert D_n\Vert}=\infty.$$ Then, for each $z\in\mathbb{C}\setminus\mathbb{R}$, $$\dim\left[\mathcal{J}(z)\right]=l.$$ In particular, the matrix-valued Jacobi equation associated with $J$ is in the limit-point case at $+\infty$.
	\end{proposition}
	
	\begin{proof}
		See Proposition 1.7 in \cite{BernardoTese} for details.
	\end{proof}
	
	\begin{remark}\label{RLPC}
		Condition \eqref{eq:Dn_condition} implies the hypothesis of Proposition \ref{fabricioSilas-Proposition2.4}. Namely, if $$C:=\sup_{n\in\mathbb{N}}\Vert D_n\Vert<\infty,$$ then $$\frac{1}{\Vert D_n\Vert}\geq\frac{1}{C}$$ for each $n\in\mathbb{N}$, and consequently $$\sum_{n=1}^\infty\frac{1}{\Vert D_n\Vert}\geq\sum_{n=1}^\infty\frac{1}{C}=\infty.$$ Since the additional term $1/\Vert D_0\Vert$ is finite, it follows that $$\sum_{n=0}^\infty\frac{1}{\Vert D_n\Vert}=\infty.$$ Therefore, for each $z\in\mathbb{C}\setminus\mathbb{R}$, $\dim\left[\mathcal{J}(z)\right]=l$ and hence the Jacobi equation associated with $J$ is in the limit-point case at $+\infty$.
	\end{remark}
	
	It follows from Remark \ref{RLPC} that $J$ is in the limit-point case at $+\infty$. Then, for each $z\in\mathbb{C}\setminus\mathbb{R}$, there exists exactly one sequence, known as the \textbf{Jost solution}, $$\{F_n(z)\}_{n\geq0}\subset M_{l,l}(\mathbb{C})$$ such that $$D_{n-1}F_{n-1}(z)+V_nF_n(z)+D_nF_{n+1}(z)=zF_n(z),$$
	\begin{equation}\label{eq:F_0=1}
		F_0(z)=\mathds{1}_{l\times l},
	\end{equation}
	and $$\sum_{n=0}^\infty\Vert F_n(z)\Vert^2<\infty,$$ i.e., for each $j\in\{1,\ldots,l\}$, $\{F_n(z)_j\}_{n\geq0}$ is a square-summable formal solution of the Jacobi recurrence equation at $z$ such that $F_0(z)_j=e_j$, where $F_n(z)_j$ denotes the $j$-th column of $F_n(z)$ and $e_j$ is the $j$-th element of the canonical basis of $\mathbb{C}^l$. Each one of these $l$ solutions is called a \textbf{Jost solution}, and they form a basis for $\mathcal{J}(z)$.
	
	\begin{proposition}\label{fabricioSilasA-Proposition2.8}
		Let $J$ be given by \eqref{fabricioSilas2.8} and, for each $p,q\in\mathbb{N}$ and each $z\in\mathbb{C}\setminus\mathbb{R}$, define $$\mathbf{G}(z;p,q):=\begin{cases}-\mathbf{u}_\mathfrak{D}(z,p)D_0^{-1}F_q(z)^t,\quad\text{if}\quad1\leq p\leq q,\\ -F_p(z)D_0^{-1}\mathbf{u}_\mathfrak{D}(z,q)^t,\quad\text{if}\quad1\leq q<p,\end{cases}$$ where $\mathbf{u}_\mathfrak{D}(z,\cdot\,)$ is the Dirichlet fundamental solution of the form \eqref{Dirichlet_condition}. Then, for each $\mathbf{u}\in\ell^2(\mathbb{N},\mathbb{C}^l)$ and each $p\in\mathbb{N}$, $$\sum_{q\in\mathbb{N}}\mathbf{G}(z;p,q)\mathbf{u}_q=[(J-z)^{-1}\mathbf{u}]_p.$$
	\end{proposition}
	
	\begin{proof}
		See Proposition 2.8 in \cite{fabricioSilasA} for details.
	\end{proof}
	
	The function $\mathbf{G}(z;p,q)$ is called the \textbf{matrix-valued Green function} or the integral kernel of the resolvent operator.
	
	Let $J:\dom(J)\sqsubseteq\ell^2(\mathbb{N},\mathbb{C}^l)\to\ell^2(\mathbb{N},\mathbb{C}^l)$ be the Jacobi operator of the form \eqref{fabricioSilas2.8}. The \textbf{one-site transfer matrix} is defined by $$T(z,n):=\begin{bmatrix}D^{-1}_n(z\mathds{1}_{l\times l}-V_n) & -D^{-1}_n\\ D_n & \mathds{O}_{l\times l}\end{bmatrix}.$$ Since the one-site transfer matrices are symplectic, one has $$\left\Vert T^{-1}(z,n)\right\Vert=\Vert T(z,n)\Vert.$$ The \textbf{global transfer matrix} is the product of one-site transfer matrices, i.e., for each $n,m\in\mathbb{N}$ with $n\geq m$, one has $$\Phi(z,n,m):=T(z,n)T(z,n-1)\cdots T(z,m+1)T(z,m).$$ Thus, $\Phi(z,n,m)$ propagates the data from site $m$ to site $n+1$. Since the one-site transfer matrices belong to $Sp(2l,\mathbb{C})$, and the symplectic group is closed under matrix multiplication, the global transfer matrix is symplectic.
	
	Finally, let us consider the formulation in terms of fundamental solutions \eqref{Dirichlet_condition} and \eqref{Neumann_condition}. For each $n>m\geq0$, it follows that $$\begin{bmatrix}\mathbf{u}_{n+1}\\ D_n\mathbf{u}_n\end{bmatrix}=\begin{bmatrix}\mathbf{u}_\mathfrak{D}(z,n+1,m) & \mathbf{u}_\mathfrak{N}(z,n+1,m)D_m^{-1}\\ D_n\mathbf{u}_\mathfrak{D}(z,n,m) & D_n\mathbf{u}_\mathfrak{N}(z,n,m)D_m^{-1}\end{bmatrix}\begin{bmatrix}\mathbf{u}_{m+1}\\ D_m\mathbf{u}_m\end{bmatrix},$$ and therefore, $$\Phi(z,n,m+1)=\begin{bmatrix}\mathbf{u}_\mathfrak{D}(z,n+1,m) & \mathbf{u}_\mathfrak{N}(z,n+1,m)D_m^{-1}\\ D_n\mathbf{u}_\mathfrak{D}(z,n,m) & D_n\mathbf{u}_\mathfrak{N}(z,n,m)D_m^{-1}\end{bmatrix}.$$
	
	Let $\phi_\xi(1):=R^J(z)\delta_\xi(1)$ where, for each $z\in\rho(J)$, $R^J(z):=(J-z)^{-1}$. Then, $\phi_\xi(1)\in\dom(J)$ and, by the definition of the resolvent, $(J-z)\phi_\xi(1)=\delta_\xi(1)$. Thus, $\phi_\xi(1)$ is the unique solution of the inhomogeneous equation $(J-z)\mathbf{u}=\delta_\xi(1)$.
	
	Its squared norm is $$\left\Vert R^J(z)\delta_\xi(1)\right\Vert_{\ell^2(\mathbb{N},\mathbb{C}^l)}^2=\Vert \phi_\xi(1)\Vert_{\ell^2(\mathbb{N},\mathbb{C}^l)}^2=\sum_{n\in\mathbb{N}}\Vert [\phi_\xi(1)]_n\Vert_{\mathbb{C}^l}^2.$$ Since
	\begin{equation}\label{eq:phi(n)}
		[\phi_\xi(1)]_n:=\left[R^J(z)\delta_\xi(1)\right]_n,
	\end{equation}
	one has $$\left\Vert R^J(z)\delta_\xi(1)\right\Vert_{\ell^2(\mathbb{N},\mathbb{C}^l)}^2=\sum_{n\in\mathbb{N}}\left\Vert[R^J(z)\delta_\xi(1)]_n\right\Vert_{\mathbb{C}^l}^2.$$
	
	This can be written in terms of the matrix-valued Green function in a basis-free way. For each $i,j\in\{1,\ldots,l\}$ and each $n\in\mathbb{N}$, let $\phi_j(1)=R^J(z)\mathbf{e}_{1,j}\in\ell^2(\mathbb{N},\mathbb{C}^l)$ and let
	\begin{eqnarray*}
		\varphi(z,n,0)_{i,j}
		&:=&\langle\mathbf{e}_{n,i},\phi_j(1)\rangle_{\ell^2(\mathbb{N},\mathbb{C}^l)}\\
		&=&\langle\mathbf{e}_{n,i},R^J(z)\mathbf{e}_{1,j}\rangle_{\ell^2(\mathbb{N},\mathbb{C}^l)}\\
		&=:&\mathbf{G}(z;n,1)_{i,j},
	\end{eqnarray*}
	where $\mathbf{G}(z;n,1)_{i,j}\in\mathbb{C}$ is the $(i,j)$-th element of the matrix-valued Green function, i.e., $$\mathbf{G}(z;n,1)=\begin{bmatrix}\mathbf{G}(z;n,1)_{1,1} & \cdots & \mathbf{G}(z;n,1)_{1,l}\\ \vdots & \ddots & \vdots\\ \mathbf{G}(z;n,1)_{l,1} & \cdots & \mathbf{G}(z;n,1)_{l,l}\end{bmatrix}.$$ Then, for each $n,m\in\mathbb{N}$, $\mathbf{G}(z;n,m)\in M_{l,l}(\mathbb{C})$ is, by definition, the $(n,m)$-th block of the resolvent operator, i.e., $$R^J(z)=\begin{bmatrix}\mathbf{G}(z;1,1) & \mathbf{G}(z;1,2) & \mathbf{G}(z;1,3) & \cdots\\ \mathbf{G}(z;2,1) & \mathbf{G}(z;2,2) & \mathbf{G}(z;2,3) & \cdots\\ \mathbf{G}(z;3,1) & \mathbf{G}(z;3,2) & \mathbf{G}(z;3,3) & \cdots\\ \vdots & \vdots & \vdots & \ddots\end{bmatrix},$$ and in a more compact notation, $R^J(z)=\left[\mathbf{G}(z;n,m)\right]_{n,m\in\mathbb{N}}$. We will sometimes write, for each $n\in\mathbb{N}$, $$\varphi(z,n,0):=\mathbf{G}(z;n,1),$$ if there is no danger of confusion. It follows that
	\begin{eqnarray}\label{R-G}
		\left\Vert R^J(z)\delta_\xi(1)\right\Vert_{\ell^2(\mathbb{N},\mathbb{C}^l)}^2
		&\overset{\text{Parseval's Identity}}{=}&\sum_{n\in\mathbb{N}}\sum_{j=1}^l\left|\left\langle\mathbf{e}_{n,j},R^J(z)\delta_\xi(1)\right\rangle_{\ell^2(\mathbb{N},\mathbb{C}^l)}\right|^2\nonumber\\
		&=&\sum_{n\in\mathbb{N}}\sum_{j=1}^l\left|\langle e_j,\mathbf{G}(z;n,1)\xi\rangle_{\mathbb{C}^l}\right|^2\nonumber\\
		&\overset{\text{Parseval's Identity}}{=}&\sum_{n\in\mathbb{N}}\left\Vert\mathbf{G}(z;n,1)\xi\right\Vert_{\mathbb{C}^l}^2.
	\end{eqnarray}
	
	\section{Dynamics for Matrix-Valued Jacobi Operators}
	
	In the lower bound case the potential sequence $\{V_n\}_{n\in\mathbb{N}}$, for each $n\in\mathbb{N}$, is assumed to be polynomially bounded, i.e., there exists $A,c>0$ such that
	\begin{equation}\label{GKT2.2}
		\Vert V_n\Vert\leq An^c.
	\end{equation}
	The condition \eqref{GKT2.2} allows for potentials with at most polynomial growth. In particular, if $\{\Vert V_n\Vert\}_{n\in\mathbb{N}}$ is unbounded, then the corresponding Jacobi operator is unbounded.
	
	Let $X:\dom(X)\sqsubseteq\ell^2(\mathbb{N},\mathbb{C}^l)\to\ell^2(\mathbb{N},\mathbb{C}^l)$ be the \textbf{position operator} defined by
	\begin{equation}\label{eq:position-operator}
		X:=\sum_{n\in\mathbb{N}}\sum_{j=1}^l n\,\langle\mathbf{e}_{n,j},\cdot\ \rangle_{\ell^2(\mathbb{N},\mathbb{C}^l)}\mathbf{e}_{n,j},
	\end{equation}
	where $$\dom(X)=\left\{\mathbf{u}\in\ell^2(\mathbb{N},\mathbb{C}^l):\sum_{n\in\mathbb{N}}\sum_{j=1}^ln^2\left|\langle\mathbf{e}_{n,j},\mathbf{u}\rangle_{\ell^2(\mathbb{N},\mathbb{C}^l)}\right|^2<\infty\right\}.$$
	
	\begin{proposition}
		The position operator of the form \eqref{eq:position-operator} is self-adjoint.
	\end{proposition}
	
	\begin{proof}
		See Proposition 1.11 in \cite{BernardoTese} for details.
	\end{proof}
	
	Let $\delta_\xi(1)\in\ell^2(\mathbb{N},\mathbb{C}^l)$, with $\Vert\xi\Vert_{\mathbb{C}^l}=1$, be the initial state. The Laplace average is, by definition, $$\left\langle\ell_{\mathbf{e}_{n,j},f(J)\delta_\xi(1)}\right\rangle(T):=\frac{2}{T}\bigintsss_0^\infty e^{-2t/T}\left|\left\langle\mathbf{e}_{n,j},e^{-itJ}f(J)\delta_\xi(1)\right\rangle_{\ell^2(\mathbb{N},\mathbb{C}^l)}\right|^2dt,$$ where $f\in C_{c,+}^\infty(I)$, $f(J)\delta_\xi(1)\neq0$ and $C_{c,+}^\infty(I):=\{f\in C_c^\infty(\mathbb{R}):f\geq0,\supp(f)\subset I\}$.
	
	We emphasize that the role of $f(J)$ is to localize the initial state in energy. Namely, the state $\delta_\xi(1)$ is spatially localized at the first site, whereas the filtered state $f(J)\delta_\xi(1)$ has spectral measure $d\mu_{f(J)\delta_\xi(1)}(E)=|f(E)|^2d\mu_{\delta_\xi(1)}(E)$ and therefore, $$\supp\bigl(\mu_{f(J)\delta_\xi(1)}\bigr)\subseteq\supp(f)\subset I.$$ This energy localization is useful since the transfer-matrix estimates employed below are obtained on prescribed energy sets. If $f=1$ on such a set $S$, its spectral contribution is unchanged, while energies outside $\supp(f)$ are removed. This also allows one to study transport locally in energy, as in \cite{GKT}. Moreover, the smooth compactly supported cutoff ensures the finiteness of the moments defined below (see Remark 4.9 in \cite{MSC} for details).
	
	In this setting, the \textbf{Laplace $p$-moment} associated with the initial state $\delta_\xi(1)$ localized at the first site and with energy "localized" in an open interval $I$, and time $T\geq 1$, reads as
	\begin{align*}
		\langle X_\ell^p\rangle(T)
		&=\frac{2}{T}\bigintsss_0^\infty e^{-2t/T}\left\Vert X^{p/2}e^{-itJ}f(J)\delta_\xi(1)\right\Vert_{\ell^2(\mathbb{N},\mathbb{C}^l)}^2dt\\
		&=\frac{2}{T}\bigintsss_0^\infty e^{-2t/T}\left\Vert\sum_{n\in\mathbb{N}}\sum_{j=1}^l n^{p/2}\left\langle\mathbf{e}_{n,j},e^{-itJ}f(J)\delta_\xi(1)\right\rangle_{\ell^2(\mathbb{N},\mathbb{C}^l)}\mathbf{e}_{n,j}\right\Vert_{\ell^2(\mathbb{N},\mathbb{C}^l)}^2 dt\\
		&=\frac{2}{T}\bigintsss_0^\infty e^{-2t/T}\sum_{n,m\in\mathbb{N}}\sum_{j,i=1}^l n^{p/2}m^{p/2}\langle\mathbf{e}_{n,j},\mathbf{e}_{m,i}\rangle_{\ell^2(\mathbb{N},\mathbb{C}^l)}\\
		&\hspace{26mm}\overline{\left\langle\mathbf{e}_{n,j},e^{-itJ}f(J)\delta_\xi(1)\right\rangle_{\ell^2(\mathbb{N},\mathbb{C}^l)}}\left\langle\mathbf{e}_{m,i},e^{-itJ}f(J)\delta_\xi(1)\right\rangle_{\ell^2(\mathbb{N},\mathbb{C}^l)}dt\\
		&=\frac{2}{T}\bigintsss_0^\infty e^{-2t/T}\sum_{n\in\mathbb{N}}\sum_{j=1}^l n^p\left|\left\langle\mathbf{e}_{n,j},e^{-itJ}f(J)\delta_\xi(1)\right\rangle_{\ell^2(\mathbb{N},\mathbb{C}^l)}\right|^2dt\\
		&\hspace{-2mm}\overset{\text{Tonelli}}{=}\sum_{n\in\mathbb{N}}\sum_{j=1}^ln^p\left\langle\ell_{\mathbf{e}_{n,j},f(J)\delta_\xi(1)}\right\rangle(T).
	\end{align*}
	Since $\langle X_\ell^p\rangle(T)$ depends on $f\in C_{c,+}^\infty(I)$ it follows that the \textbf{moment transport exponents}\footnote{We are following \cite{GKT}.} are given by $$\beta_\ell^-(p,f):=\liminf_{T\to\infty}\frac{\log[\langle X_\ell^p\rangle(T)]}{p\log(T)}$$ and $$\beta_\ell^+(p,f):=\limsup_{T\to\infty}\frac{\log[\langle X_\ell^p\rangle(T)]}{p\log(T)},$$ where $f\in C_{c,+}^\infty(I)$ is such that $f(J)\delta_\xi(1)\neq0$. To characterize transport near a given energy, we introduce the interval-dependent transport exponents $\beta_\ell^\pm(p,I)$ and the local transport exponents $\beta_\ell^\pm(p,E)$, defined by $$\beta_\ell^\pm(p,I):=\sup_{\substack{f\in C_{c,+}^\infty(I)\\ f(J)\delta_\xi(1)\neq0}}\beta_\ell^\pm(p,f)\qquad\text{and}\qquad\beta_\ell^\pm(p,E):=\inf_{I\ni E}\beta_\ell^\pm(p,I).$$
	
	Now, observe that the transport exponents are nonnegative. Namely, since $X\geq\mathds{1}_{\ell^2(\mathbb{N},\mathbb{C}^l)}$ and $e^{-itJ}$ is unitary, for each $f\in C_{c,+}^\infty(I)$ satisfying $f(J)\delta_\xi(1)\neq0$, one has
	\begin{align*}
		\langle X_\ell^p\rangle(T)
		&=\frac{2}{T}\int_0^\infty e^{-2t/T}\left\Vert X^{p/2}e^{-itJ}f(J)\delta_\xi(1)\right\Vert_{\ell^2(\mathbb{N},\mathbb{C}^l)}^2dt\\
		&\geq\left\Vert f(J)\delta_\xi(1)\right\Vert_{\ell^2(\mathbb{N},\mathbb{C}^l)}^2>0.
	\end{align*}
	Consequently, $$0\leq\beta_\ell^-(p,f)\leq\beta_\ell^+(p,f).$$ The same conclusion holds for the interval and local transport exponents whenever they are defined.
	
	Moreover, these exponents are nondecreasing functions of $p>0$. To see this, let $0<p<q$. It follows from the Hölder's inequality that $$\langle X_\ell^p\rangle(T)\leq\langle X_\ell^q\rangle(T)^{p/q}\left\Vert f(J)\delta_\xi(1)\right\Vert_{\ell^2(\mathbb{N},\mathbb{C}^l)}^{2(1-p/q)}.$$ Since the norm on the right-hand side is independent of $T$, it follows that $$\beta_\ell^\pm(p,f)\leq\beta_\ell^\pm(q,f).$$ Taking the supremum over the admissible functions $f$ and then the infimum over open intervals containing $E$, one concludes that $$\beta_\ell^\pm(p,I)\leq\beta_\ell^\pm(q,I)\qquad\text{and}\qquad\beta_\ell^\pm(p,E)\leq\beta_\ell^\pm(q,E).$$
	
	Finally, under the hypotheses of Proposition L.2 in \cite{BernardoTese}, for each $r\in\mathbb{N}$ satisfying $2r>p+1$, there exists a constant $C_{p,r,f}>0$ such that, for each $T>1$, $$\langle X_\ell^p\rangle(T)\leq C_{p,r,f}T^{2(r+1)}.$$ Hence, $$\beta_\ell^\pm(p,f)\leq\frac{2(r+1)}{p}.$$ Choosing $r=\lfloor(p+1)/2\rfloor+1$, one has $$\beta_\ell^\pm(p,f)\leq1+\frac{5}{p}.$$ Since this bound is independent of $f$, it also holds for the interval and local transport exponents. Therefore, for each $p>0$, $$0\leq\beta_\ell^-(p,E)\leq\beta_\ell^+(p,E)\leq1+\frac{5}{p},$$ whenever the corresponding exponents are defined.
	
	In particular, monotonicity and the preceding upper bound ensure that the limits $$\beta_\ell^\pm(\infty,I):=\lim_{p\to\infty}\beta_\ell^\pm(p,I)\qquad\text{and}\qquad\beta_\ell^\pm(\infty,E):=\lim_{p\to\infty}\beta_\ell^\pm(p,E)$$ exist and belong to $[0,1]$. For further details, see \cite{GKT}.
	
	\section{Lower Bound for the Quantum Dynamics of Matrix-Valued Jacobi Operators}
	
	Let $\delta_\xi(1)\in\ell^2(\mathbb{N},\mathbb{C}^l)$, with $\Vert\xi\Vert_{\mathbb{C}^l}=1$, be the initial state. Let $E_0\in\mathbb{R}$. Define the truncated self-adjoint Dirichlet realization of Jacobi operator, $J^{(E_0,N)}$, by replacing the self-adjoint Dirichlet realization of Jacobi operator after the site $N>0$ with constant free-tail coefficients,
	\begin{equation}\label{eq:truncated-realization-Jacobi-chapter2}
		\Bigl(J^{(E_0,N)}\mathbf{u}\Bigr)_n:=\begin{cases}(J\mathbf{u})_n,\quad & n\leq N\\ D_{N}\mathbf{u}_N+E_0\mathbf{u}_{N+1}+\mathds{1}_{l\times l}\mathbf{u}_{N+2},\quad & n=N+1\\ \mathds{1}_{l\times l}\mathbf{u}_{n-1}+E_0\mathbf{u}_n+\mathds{1}_{l\times l}\mathbf{u}_{n+1}\quad & n\geq N+2.\end{cases}
	\end{equation}
	We denote by $\mu_{\delta_\xi(1)}^{(E_0,N)}$ the spectral measure corresponding to $\delta_\xi(1)$ and $J^{(E_0,N)}$, and by $$R^{(E_0,N)}(z)=\Bigl(J^{(E_0,N)}-z\Bigr)^{-1}$$ the associated resolvent. We also denote by $T^{(E_0,N)}(z,n)$ and $\Phi^{(E_0,N)}(z,n,m)$ the one-site and global transfer matrices associated with $J^{(E_0,N)}$, respectively.
	
	\subsection{Preliminary Results}
	
	\begin{lemma}\label{lem:wronskiano}
		Let $\mathbf{u},\mathbf{v}\in(\mathbb{C}^l)^\mathbb{N}$ be formal solutions, with $\mathbf{v}$ nontrivial, to the eigenvalue equation and let $W$ be the Wronskian of $\mathbf{u}$ and $\mathbf{v}$ at $n$. Then, one has $$\frac{|W_n(\mathbf{u},\mathbf{v})|^2}{\Vert D_{n-1}\mathbf{v}_{n-1}\Vert_{\mathbb{C}^l}^2+\Vert\mathbf{v}_n\Vert_{\mathbb{C}^l}^2}\leq\Vert D_{n-1}\mathbf{u}_{n-1}\Vert_{\mathbb{C}^l}^2+\Vert\mathbf{u}_n\Vert_{\mathbb{C}^l}^2.$$
	\end{lemma}
	
	\begin{proof}
		Firstly, note that $$\Vert D_{n-1}\mathbf{v}_{n-1}\Vert_{\mathbb{C}^l}^2+\Vert\mathbf{v}_n\Vert_{\mathbb{C}^l}^2\neq0.$$ Namely, if the sum were zero, the nonnegativity of both terms would imply $$D_{n-1}\mathbf{v}_{n-1}=0\qquad\text{and}\qquad\mathbf{v}_n=0.$$ Since $D_{n-1}$ is nonsingular, it follows that $\mathbf{v}_{n-1}=0$. Thus, two consecutive values of the solution vanish. Since the matrices $D_n$ are nonsingular, the second-order recurrence relation implies that $\mathbf{v}$ is identically zero, contradicting the hypothesis that $\mathbf{v}$ is nontrivial.
		
		The Wronskian of $\mathbf{u}$ and $\mathbf{v}$ at $n$ is
		\begin{align*}
			W_n(\mathbf{u},\mathbf{v})
			&=\Bigl\langle D_{n-1}\overline{\mathbf{u}_n},\mathbf{v}_{n-1}\Bigr\rangle_{\mathbb{C}^l}-\Bigl\langle D_{n-1}\overline{\mathbf{v}_n},\mathbf{u}_{n-1}\Bigr\rangle_{\mathbb{C}^l}\\
			&=\Bigl\langle\overline{\mathbf{u}_n},D_{n-1}\mathbf{v}_{n-1}\Bigr\rangle_{\mathbb{C}^l}-\Bigl\langle\overline{\mathbf{v}_n},D_{n-1}\mathbf{u}_{n-1}\Bigr\rangle_{\mathbb{C}^l}.
		\end{align*}
		It follows from the triangle inequality and from the Cauchy-Schwarz inequality in $\mathbb{C}^l$ that
		\begin{align*}
			|W_n(\mathbf{u},\mathbf{v})|
			&\leq\left|\Bigl\langle\overline{\mathbf{u}_n},D_{n-1}\mathbf{v}_{n-1}\Bigr\rangle_{\mathbb{C}^l}\right|+\left|\Bigl\langle\overline{\mathbf{v}_n},D_{n-1}\mathbf{u}_{n-1}\Bigr\rangle_{\mathbb{C}^l}\right|\\
			&\leq\Vert\mathbf{u}_n\Vert_{\mathbb{C}^l}\Vert D_{n-1}\mathbf{v}_{n-1}\Vert_{\mathbb{C}^l}+\Vert D_{n-1}\mathbf{u}_{n-1}\Vert_{\mathbb{C}^l}\Vert\mathbf{v}_n\Vert_{\mathbb{C}^l}.
		\end{align*}
		
		Now, consider the vectors $$x:=\begin{bmatrix}\Vert\mathbf{u}_n\Vert_{\mathbb{C}^l} \\ \Vert D_{n-1}\mathbf{u}_{n-1}\Vert_{\mathbb{C}^l}\end{bmatrix}\in\mathbb{R}^2\qquad\text{and}\qquad y:=\begin{bmatrix}\Vert D_{n-1}\mathbf{v}_{n-1}\Vert_{\mathbb{C}^l} \\ \Vert\mathbf{v}_n\Vert_{\mathbb{C}^l}\end{bmatrix}\in\mathbb{R}^2.$$ It follows from the Cauchy-Schwarz inequality in $\mathbb{R}^2$ that
		\begin{align*}
			|W_n(\mathbf{u},\mathbf{v})|
			&\leq\langle x,y\rangle_{\mathbb{R}^2}\\
			&\leq\Vert x\Vert_{\mathbb{R}^2}\Vert y\Vert_{\mathbb{R}^2}\\
			&=\Bigl(\Vert\mathbf{u}_n\Vert_{\mathbb{C}^l}^2+\Vert D_{n-1}\mathbf{u}_{n-1}\Vert_{\mathbb{C}^l}^2\Bigr)^{1/2}\Bigl(\Vert D_{n-1}\mathbf{v}_{n-1}\Vert_{\mathbb{C}^l}^2+\Vert\mathbf{v}_n\Vert_{\mathbb{C}^l}^2\Bigr)^{1/2}.
		\end{align*}
		Squaring both sides gives
		\begin{equation*}
			|W_n(\mathbf{u},\mathbf{v})|^2\leq\Bigl(\Vert D_{n-1}\mathbf{u}_{n-1}\Vert_{\mathbb{C}^l}^2+\Vert\mathbf{u}_n\Vert_{\mathbb{C}^l}^2\Bigr)\Bigl(\Vert D_{n-1}\mathbf{v}_{n-1}\Vert_{\mathbb{C}^l}^2+\Vert\mathbf{v}_n\Vert_{\mathbb{C}^l}^2\Bigr).
		\end{equation*}
		
		Since the second factor on the right-hand side is strictly positive, one has $$\frac{|W_n(\mathbf{u},\mathbf{v})|^2}{\Vert D_{n-1}\mathbf{v}_{n-1}\Vert_{\mathbb{C}^l}^2+\Vert\mathbf{v}_n\Vert_{\mathbb{C}^l}^2}\leq\Vert D_{n-1}\mathbf{u}_{n-1}\Vert_{\mathbb{C}^l}^2+\Vert\mathbf{u}_n\Vert_{\mathbb{C}^l}^2.$$
	\end{proof}
	
	The following result presents a lower bound for the Radon-Nikodym derivative of $\mu_{\delta_\xi(1)}^{(E_0,N)}$ with respect to the Lebesgue measure.
	
	\begin{proposition}[Matrix-valued analogue of Lemma 3.1 in \cite{GKT}]\label{GKT-Lemma3.1}
		Let $J$ be the Jacobi operator of the form \eqref{fabricioSilas2.8} and let $J^{(E_0,N)}$ be the truncated self-adjoint Dirichlet realization operator of the form \eqref{eq:truncated-realization-Jacobi-chapter2}. Then, there exists a finite constant $C>0$ such that for each $E_0\in\mathbb{R}$, each unit vector $\xi\in\mathbb{C}^l$, each $N>1$ and for Lebesgue almost every $E\in[E_0-1,E_0+1]$, $$\frac{C}{\Vert\Phi(E,N,1)\Vert^2}\leq\left(\frac{d\mu^{(E_0,N)}_{\delta_\xi(1),\mathrm{ac}}}{dx}\right)(E),$$ where $\Phi(E,N,1)$ is the transfer matrix of $J^{(E_0,N)}$, which coincides with the same transfer matrix for the original operator $J$.
	\end{proposition}
	
	\begin{proof}
		As usual, we write $d\mu/dx$ for the Radon-Nikodym derivative with respect to the Lebesgue measure. We split the proof into four parts.
		
		\medskip
		\noindent\textbf{Part 1. The Radon-Nikodym derivative.}
		\medskip
		
		Let $P^{(E_0,N)}$ be the projection-valued measure associated with $J^{(E_0,N)}$. The scalar spectral measure associated with $\delta_\xi(1)$ is defined by
		\begin{equation}\label{eq:scalar-spectral-measure-GKT}
			\mu_{\delta_\xi(1)}^{(E_0,N)}(B):=\left\langle\delta_\xi(1),P^{(E_0,N)}(B)\delta_\xi(1)\right\rangle_{\ell^2(\mathbb{N},\mathbb{C}^l)},
		\end{equation}
		for each Borel set $B\subseteq\mathbb{R}$. It follows from the Spectral Theorem that, for each $z\in\mathbb{C}\setminus\mathbb{R}$, $$\left\langle\delta_\xi(1),R^{(E_0,N)}(z)\delta_\xi(1)\right\rangle_{\ell^2(\mathbb{N},\mathbb{C}^l)}=\int_{\mathbb{R}}\frac{1}{x-z}\,d\mu_{\delta_\xi(1)}^{(E_0,N)}(x).$$
		
		Then, it follows from the Stieltjes inversion formula (see Theorem F.6, item (ii), in \cite{konrad}) that, for Lebesgue almost every $E\in\mathbb{R}$,
		\begin{equation}\label{eq:RN-resolvent-GKT}
			\left(\frac{d\mu_{\delta_\xi(1),\mathrm{ac}}^{(E_0,N)}}{dx}\right)(E)=\frac{1}{\pi}\lim_{\varepsilon\downarrow0}\Im\left\langle\delta_\xi(1),R^{(E_0,N)}(E+i\varepsilon)\delta_\xi(1)\right\rangle_{\ell^2(\mathbb{N},\mathbb{C}^l)}.
		\end{equation}
		Moreover, by the resolvent identity and the self-adjointness of $J^{(E_0,N)}$, for each $\varepsilon>0$, one gets
		\begin{equation}\label{eq:imaginary-resolvent-GKT}
			\Im\left\langle\delta_\xi(1),R^{(E_0,N)}(E+i\varepsilon)\delta_\xi(1)\right\rangle_{\ell^2(\mathbb{N},\mathbb{C}^l)}=\varepsilon\left\Vert R^{(E_0,N)}(E+i\varepsilon)\delta_\xi(1)\right\Vert_{\ell^2(\mathbb{N},\mathbb{C}^l)}^2.
		\end{equation}
		
		Consequently, for Lebesgue almost every $E\in\mathbb{R}$, one has $$\left(\frac{d\mu_{\delta_\xi(1),\mathrm{ac}}^{(E_0,N)}}{dx}\right)(E)=\frac{1}{\pi}\lim_{\varepsilon\downarrow0}\varepsilon\left\Vert R^{(E_0,N)}(E+i\varepsilon)\delta_\xi(1)\right\Vert_{\ell^2(\mathbb{N},\mathbb{C}^l)}^2.$$
		
		\medskip
		\noindent\textbf{Part 2. Upper bound for $\Phi_0(E+i\varepsilon,n,m)$.}
		\medskip
		
		Now, set $\phi_\xi^{(E_0,N)}(1):=R^{(E_0,N)}(E+i\varepsilon)\delta_\xi(1)$ for each $\varepsilon>0$. Then,
		\begin{equation}\label{GKT3.4}
			\Bigl\Vert R^{(E_0,N)}(E+i\varepsilon)\delta_\xi(1)\Bigr\Vert_{\ell^2(\mathbb{N},\mathbb{C}^l)}^2\geq\frac{1}{2}\sum_{n=N+1}^\infty\left(\Bigl\Vert\Bigl[\phi_\xi^{(E_0,N)}(1)\Bigr]_n\Bigr\Vert_{\mathbb{C}^l}^2+\Bigl\Vert\Bigl[\phi_\xi^{(E_0,N)}(1)\Bigr]_{n+1}\Bigr\Vert_{\mathbb{C}^l}^2\right).
		\end{equation}
		By using the transfer matrix representation for $J^{(E_0,N)}$ and since the one-site transfer matrices are symplectic, it follows that, for each $n\geq N+1$,
		\begin{align}\label{GKT3.5}
			&\Bigl\Vert D_N\Bigl[\phi_\xi^{(E_0,N)}(1)\Bigr]_N\Bigr\Vert_{\mathbb{C}^l}^2+\Bigl\Vert\Bigl[\phi_\xi^{(E_0,N)}(1)\Bigr]_{N+1}\Bigr\Vert_{\mathbb{C}^l}^2\nonumber\\
			&\hspace{28mm}\leq\left\Vert\Phi^{(E_0,N)}(E+i\varepsilon,n,N+1)\right\Vert^2\left(\Bigl\Vert\Bigl[\phi_\xi^{(E_0,N)}(1)\Bigr]_{n+1}\Bigr\Vert_{\mathbb{C}^l}^2+\Bigl\Vert\Bigl[\phi_\xi^{(E_0,N)}(1)\Bigr]_n\Bigr\Vert_{\mathbb{C}^l}^2\right).
		\end{align}
		
		Now, note that $\Phi^{(E_0,N)}(E+i\varepsilon,n,N+1)=\Phi_0(E-E_0+i\varepsilon,n,N+1)$ for each $n\geq N+1$, where $\Phi_0$ is the global transfer matrix of the free Laplacian, i.e., for each $n\geq m$, $$\Phi_0(z,n,m)=A_0(z)^{n-m+1}\qquad\text{where}\qquad A_0(z):=\begin{bmatrix}z\mathds{1}_{l\times l} & -\mathds{1}_{l\times l}\\ \mathds{1}_{l\times l} & \mathds{O}_{l\times l}\end{bmatrix}.$$ Moreover, for each $E\in(-2,2)$ it follows that $A_0(E)$ is elliptic. Then, for $I\subset(-2,2)$ compact, one has
		\begin{equation}\label{GKT3.6}
			\sup_{E\in I}\sup_{n\geq m}\Vert\Phi_0(E,n,m)\Vert\leq C_1,
		\end{equation}
		where $C_1>0$ is a constant. Namely, for each $z\in\mathbb{C}$, one has $$\det\begin{bmatrix}(z-\lambda)\mathds{1}_{l\times l} & -\mathds{1}_{l\times l}\\ \mathds{1}_{l\times l} & -\lambda\mathds{1}_{l\times l}\end{bmatrix}=(\lambda^2-z\lambda+1)^l,$$ from which it follows that its eigenvalues are $$\lambda=\frac{z\pm\sqrt{z^2-4}}{2}.$$
		
		In the particular case where $E=2\cos(\theta)$, with $\theta\in[\theta_-,\theta_+]\Subset(0,\pi)$, one has $\lambda=e^{\pm i\theta}$ are the eigenvalues of $A_0(E)$. Then, the eigenvalues of $A_0(E)$ have modulus 1 and, by Jordan Canonical Form Theorem, there exists a nonsingular matrix $U_E\in M_{2l,2l}(\mathbb{C})$ such that $$U_E^{-1}A_0(E)U_E=R(\theta_E)\otimes\mathds{1}_{l\times l}=:\mathcal{R}(\theta_E),$$ where $R(\theta_E)$ is the rotation matrix $$R(\theta_E)=\begin{bmatrix}\cos(\theta_E) & \sin(\theta_E)\\ -\sin(\theta_E) & \cos(\theta_E)\end{bmatrix},$$ where $\theta_E=\theta(E)$ since $\theta_E=\arccos(E/2)\in[\theta_-,\theta_+]\Subset(0,\pi)$. So, one has $$A_0(E)^n=U_E\mathcal{R}(\theta_E)^nU_E^{-1},$$ from which it follows that $$\Vert A_0(E)^n\Vert=\left\Vert U_E\mathcal{R}(\theta_E)^nU_E^{-1}\right\Vert\leq\Vert U_E\Vert\Vert U_E^{-1}\Vert,$$ and \eqref{GKT3.6} follows with $C_1:=\underset{E\in I}{\sup}(\Vert U_E\Vert\Vert U_E^{-1}\Vert)$. Since $U_E$ can be chosen continuously on $(-2,2)$, the finiteness of $C_1$ follows from the compactness of $I$.
		
		Now, set $I:=[-1,1]$. For each $|E|\leq1$ and $\varepsilon\in(0,1]$, one has $$A_0(E+i\varepsilon)-A_0(E)=i\varepsilon\begin{bmatrix}\mathds{1}_{l\times l} & \mathds{O}_{l\times l} \\ \mathds{O}_{l\times l} & \mathds{O}_{l\times l}\end{bmatrix},$$ and hence $$\Vert A_0(E+i\varepsilon)-A_0(E)\Vert=\varepsilon.$$ It follows from the telescopic identity for powers that, for each $r\in\mathbb{N}$, $$A_0(E+i\varepsilon)^r-A_0(E)^r=\sum_{j=0}^{r-1}A_0(E)^{r-1-j}[A_0(E+i\varepsilon)-A_0(E)]A_0(E+i\varepsilon)^j.$$ Therefore, by \eqref{GKT3.6}, $$\Vert A_0(E+i\varepsilon)^r\Vert\leq C_1+C_1\varepsilon\sum_{j=0}^{r-1}\Vert A_0(E+i\varepsilon)^j\Vert.$$ An induction on $r\in\mathbb{N}\cup\{0\}$ then yields $$\Vert A_0(E+i\varepsilon)^r\Vert\leq C_1(1+C_1\varepsilon)^r.$$ Consequently, since $\Phi_0(z,n,m)=A_0(z)^{n-m+1}$, for each $|E|\leq1$, each $\varepsilon\in(0,1]$ and each $n\geq m$, one obtains
		\begin{equation}\label{GKT3.7}
			\Vert\Phi_0(E+i\varepsilon,n,m)\Vert\leq C_2(1+C_2\varepsilon)^{n-m+1},
		\end{equation}
		where $C_2:=\max\{C_1,1\}$.
		
		\medskip
		\noindent\textbf{Part 3. The constancy of Wronskian.}
		\medskip
		
		Now, for $z=E+i\varepsilon$, it follows from \eqref{eq:phi(n)} and from \eqref{R-G} that $$\Bigl[\phi_\xi^{(E_0,N)}(1)\Bigr]_n=\mathbf{G}^{(E_0,N)}(z;n,1)\xi.$$ Moreover, for each $n\geq2$, it follows from Proposition \ref{fabricioSilasA-Proposition2.8} that $$\Bigl[\phi_\xi^{(E_0,N)}(1)\Bigr]_n=-F_n^{(E_0,N)}(z)D_0^{-1}\mathbf{u}_\mathfrak{D}^{(E_0,N)}(z,1)^t\xi=-F_n^{(E_0,N)}(z)D_0^{-1}\xi.$$ For each $n\geq0$, define $$\widetilde{\phi}_\xi^{(E_0,N)}(n):=-F_n^{(E_0,N)}(z)D_0^{-1}\xi.$$ Then, $\bigl\{\widetilde{\phi}_\xi^{(E_0,N)}(n)\bigr\}_{n\geq0}$ is a formal solution of the homogeneous Jacobi equation and, for each $n\geq2$, one has $\widetilde{\phi}_\xi^{(E_0,N)}(n)=\bigl[\phi_\xi^{(E_0,N)}(1)\bigr]_n$.
		
		Fix $j\in\{1,\ldots,l\}$ and let $\mathbf{u}_\mathfrak{D}^{(E_0,N)}(z,n)_j$ be the $j$-th column of the Dirichlet solution at $n$. Since, for each $n\in\{1,\ldots,N\}$, $J^{(E_0,N)}$ and $J$ coincide, their Dirichlet fundamental solutions coincide up to the value at $N+1$. Moreover, both $\widetilde{\phi}_\xi^{(E_0,N)}(n)$ and $\mathbf{u}_\mathfrak{D}^{(E_0,N)}(z,n)_j$ satisfy the same homogeneous recurrence equation for each $n\in\{1,\ldots,N\}$. Hence,
		\begin{align*}
			&W_{n+1}\left(\left\{\widetilde{\phi}_\xi^{(E_0,N)}(n)\right\}_{n\geq0},\left\{\mathbf{u}_\mathfrak{D}^{(E_0,N)}(z,n)_j\right\}_{n\geq0}\right)\\
			&\hspace{50mm}=W_n\left(\left\{\widetilde{\phi}_\xi^{(E_0,N)}(n)\right\}_{n\geq0},\left\{\mathbf{u}_\mathfrak{D}^{(E_0,N)}(z,n)_j\right\}_{n\geq0}\right)
		\end{align*}
		Then, their Wronskian is independent of $n$. Therefore, it follows from the constancy of the Wronskian that it suffices to show that for $n=1$. Therefore, for each $n\in\{1,\ldots,N\}$, it follows from \eqref{eq:wronskiano} and from the normalization condition $F_0^{(E_0,N)}(z)=\mathds{1}_{l\times l}$ that
		\begin{align*}
			W_1\left(\left\{\widetilde{\phi}_\xi^{(E_0,N)}(n)\right\}_{n\geq0},\left\{\mathbf{u}_\mathfrak{D}^{(E_0,N)}(z,n)_j\right\}_{n\geq0}\right)
			&=W_1\left(\left\{\widetilde{\phi}_\xi^{(E_0,N)}(n)\right\}_{n\geq0},\{\mathbf{u}_\mathfrak{D}(z,n)_j\}_{n\geq0}\right)\\
			&=\left\langle -D_0\overline{F_1^{(E_0,N)}(z)D_0^{-1}\xi},\mathbf{u}_\mathfrak{D}(z,0)_j\right\rangle_{\mathbb{C}^l}\\
			&\hspace{15mm}-\left\langle D_0\overline{\mathbf{u}_\mathfrak{D}(z,1)_j},-F_0^{(E_0,N)}(z)D_0^{-1}\xi\right\rangle_{\mathbb{C}^l}\\
			&=\xi_j\\
			&=W_j
		\end{align*}
		Since the preceding identity holds for each $j\in\{1,\ldots,l\}$, choose $j\in\{1,\ldots,l\}$ such that $|\xi_j|=\underset{1\leq m\leq l}{\max}|\xi_m|$. Since $\Vert\xi\Vert_{\mathbb{C}^l}=1$, one has $$1=\sum_{m=1}^l|\xi_m|^2\leq l\max_{1\leq m\leq l}|\xi_m|^2=l|\xi_j|^2.$$ Then, $$|W_j|\geq\frac{1}{\sqrt{l}}.$$
		
		\medskip
		\noindent\textbf{Part 4. Lower bound for Radon-Nikodym derivative.}
		\medskip
		
		Now, set $m=N+1$ and by plugging \eqref{GKT3.5} and \eqref{GKT3.7} into \eqref{GKT3.4}, one gets $$\varepsilon\Bigl\Vert R^{(E_0,N)}(E+i\varepsilon)\delta_\xi(1)\Bigr\Vert_{\ell^2(\mathbb{N},\mathbb{C}^l)}^2\geq\frac{1}{6C_2^3}\left(\Bigl\Vert D_N\Bigl[\phi_\xi^{(E_0,N)}(1)\Bigr]_N\Bigr\Vert_{\mathbb{C}^l}^2+\Bigl\Vert\Bigl[\phi_\xi^{(E_0,N)}(1)\Bigr]_{N+1}\Bigr\Vert_{\mathbb{C}^l}^2\right),$$ where one has used that $\underset{n\geq N+1}{\sum}\left(1+C_2\varepsilon\right)^{-2(n-N)}\geq1/(3C_2\varepsilon)$ for $0<\varepsilon\leq C_2^{-1}$. Then, it follows from Lemma \ref{lem:wronskiano} and from $\Phi^{(E_0,N)}(z,N,1)=\Phi(z,N,1)$ that
		\begin{equation}\label{limiteinferior}
			\varepsilon\Bigl\Vert R^{(E_0,N)}(E+i\varepsilon)\delta_\xi(1)\Bigr\Vert_{\ell^2(\mathbb{N},\mathbb{C}^l)}^2\geq\frac{|W_j|^2}{6C_2^3}\frac{1}{\Vert\Phi(E+i\varepsilon,N,1)\Vert^2},
		\end{equation}
		where one has used
		\begin{align*}
			\begin{bmatrix}\mathbf{u}_\mathfrak{D}(E+i\varepsilon,N+1)_j \\ [D_N\mathbf{u}_\mathfrak{D}(E+i\varepsilon,N)]_j\end{bmatrix}
			&=\Phi(E+i\varepsilon,N,1)\begin{bmatrix}\mathbf{u}_\mathfrak{D}(E+i\varepsilon,1)_j\\ [D_0\mathbf{u}_\mathfrak{D}(E+i\varepsilon,0)]_j\end{bmatrix}\\
			&=\Phi(E+i\varepsilon,N,1)\begin{bmatrix}e_j\\ 0\end{bmatrix}.
		\end{align*}
		
		Finally, since the map $z\longmapsto\Phi(z,N,1)$ is continuous, one has $$\lim_{\varepsilon\to0}\Vert\Phi(E+i\varepsilon,N,1)\Vert=\Vert\Phi(E,N,1)\Vert.$$ Therefore, $$\left(\frac{d\mu^{(E_0,N)}_{\delta_\xi(1),\mathrm{ac}}}{dx}\right)(E)=\frac{1}{\pi}\lim_{\varepsilon\to0}\,\varepsilon\Bigl\Vert R^{(E_0,N)}(E+i\varepsilon)\delta_\xi(1)\Bigr\Vert_{\ell^2(\mathbb{N},\mathbb{C}^l)}^2\geq\frac{1}{6\pi lC_2^3}\frac{1}{\Vert\Phi(E,N,1)\Vert^2}.$$
	\end{proof}
	
	\begin{proposition}[\textbf{Combes-Thomas Estimate}]\label{pro:Combes-Thomas}
		Let $J$ be the Jacobi operator of the form \eqref{fabricioSilas2.8} and let $z\in\rho(J)$. Then, there exists a constant $\varrho\geq1$ such that for each $\xi,\zeta\in\mathbb{C}^l$ with $\Vert\xi\Vert_{\mathbb{C}^l}=\Vert\zeta\Vert_{\mathbb{C}^l}=1$ and each $n,m\in\mathbb{N}$, one has $$\left|\left\langle\delta_\zeta(m),(J-z)^{-1}\delta_\xi(n)\right\rangle_{\ell^2(\mathbb{N},\mathbb{C}^l)}\right|\leq\frac{2}{\varsigma}e^{-\min\left\{1,\frac{\varsigma}{\varrho}\right\}|n-m|},$$ where $\varsigma:=\dist[z,\sigma(J)]$.
	\end{proposition}
	
	\begin{proof}
		Let $\alpha>0$ and define the diagonal operators $P_{\pm\alpha}$ by $$(P_{\pm\alpha}\mathbf{u})_n:=e^{\pm\alpha n}\mathbf{u}_n,$$ on their natural domains. Set $$Q_\alpha:=(e^\alpha-1)\mathcal{D}+(e^{-\alpha}-1)\mathcal{D}^*,$$ and let $$\beta:=\max\left\{1,\sup_{n\in\mathbb{N}}\Vert D_n\Vert\right\}.$$ Since $\mathcal{D}$ and $\mathcal{D}^*$ are bounded, one has $$\Vert Q_\alpha\Vert\leq\beta\left(|e^\alpha-1|+|e^{-\alpha}-1|\right)\leq2\beta\alpha e^\alpha.$$ Moreover, $P_{-\alpha}$ is bounded and preserves $\dom(J)=\dom(\mathcal{V})$, since it commutes with $\mathcal{V}$ and $\Vert P_{-\alpha}\Vert\leq1$. A direct computation using the Dirichlet boundary condition gives
		\begin{equation}\label{eq:intertwining-identity}
			(J-z+Q_\alpha)P_{-\alpha}=P_{-\alpha}(J-z)\quad\text{on}\quad\dom(J).
		\end{equation}
		
		Let $\varsigma:=\dist[z,\sigma(J)]>0$ and choose $$\alpha:=\min\left\{1,\frac{\varsigma}{4e\beta}\right\}.$$ Then, $\Vert Q_\alpha\Vert\leq\varsigma/2$, and therefore $$\Vert(J-z)^{-1}Q_\alpha\Vert\leq\frac{1}{2}.$$ It follows from the Neumann series that $J-z+Q_\alpha$ is invertible and $$\Vert(J-z+Q_\alpha)^{-1}\Vert\leq\frac{2}{\varsigma}.$$
		
		The identity \eqref{eq:intertwining-identity} implies, for each $\mathbf{u}\in\dom(P_\alpha)$, $$P_{-\alpha}(J-z)^{-1}P_\alpha\mathbf{u}=(J-z+Q_\alpha)^{-1}\mathbf{u}.$$ Consequently, for unit vectors $\xi,\zeta\in\mathbb{C}^l$ and $n\geq m$, one obtains
		\begin{align*}
			\left|\left\langle\delta_\zeta(m),(J-z)^{-1}\delta_\xi(n)\right\rangle_{\ell^2(\mathbb{N},\mathbb{C}^l)}\right|
			&=e^{-\alpha(n-m)}\left|\left\langle\delta_\zeta(m),(J-z+Q_\alpha)^{-1}\delta_\xi(n)\right\rangle_{\ell^2(\mathbb{N},\mathbb{C}^l)}\right|\\
			&\leq\frac{2}{\varsigma}e^{-\alpha(n-m)}.
		\end{align*}
		
		For $m>n$, the same estimate follows from $$[(J-z)^{-1}]^*=(J-\overline{z})^{-1}$$ and $$\dist[\overline{z},\sigma(J)]=\dist[z,\sigma(J)].$$ Thus, setting $\varrho:=4e\beta$, one concludes that $$\left|\left\langle\delta_\zeta(m),(J-z)^{-1}\delta_\xi(n)\right\rangle_{\ell^2(\mathbb{N},\mathbb{C}^l)}\right|\leq\frac{2}{\varsigma}e^{-\min\left\{1,\frac{\varsigma}{\varrho}\right\}|n-m|}.$$
	\end{proof}
	
	\subsection{Spectral Measure Approximating Results}
	
	\begin{lemma}[Matrix-valued analogue of Lemma A.1 in \cite{GKT}]\label{GKT-LemmaA.1}
		For each $i\in\{1,2\}$ let $$(J_i\mathbf{u})_n:=D_{n-1}^i\mathbf{u}_{n-1}+V_n^i\mathbf{u}_n+D_n^i\mathbf{u}_{n+1},$$ be Jacobi operators of the form \eqref{fabricioSilas2.8}, such that there exists $N\in\mathbb{N}$ so that $V_n^1-V_n^2=0$ and $D_n^1-D_n^2=0$ for each $1\leq n\leq N$, and that there exist positive constants $A,c$ so that
		\begin{equation}\label{GKTA.12V}
			\left\Vert V_n^1-V_n^2\right\Vert\leq An^c\quad\text{for each}\quad n>N.
		\end{equation}
		Let $f\in C_c^\infty(\mathbb{R})$ with $0\leq f\leq1$ and let $\sigma,M>0$. There exist constants $C_1>0$ and $m$ such that, for each $N^{-\frac{1}{1+\sigma}}<\varepsilon<1$, each $x\in\mathbb{R}$ and each $\xi\in\mathbb{C}^l$ with $\Vert\xi\Vert_{\mathbb{C}^l}=1$, $$\left|\langle\delta_\xi(1),f_{x,\varepsilon}(J_1)\delta_\xi(1)\rangle_{\ell^2(\mathbb{N},\mathbb{C}^l)}-\langle\delta_\xi(1),f_{x,\varepsilon}(J_2)\delta_\xi(1)\rangle_{\ell^2(\mathbb{N},\mathbb{C}^l)}\right|\leq C_1(1+|x|)^m\varepsilon^M,$$ where $f_{x,\varepsilon}(y)=f[(y-x)/\varepsilon]$. As a consequence, if $I$ is a compact interval, there exists a finite constant $C_2>0$ such that, for each $N^{-\frac{1}{1+\sigma}}<\varepsilon<1$ and $x\in I$, $$\mu_{\delta_\xi(1)}^{J_1}(x-\varepsilon,x+\varepsilon)\geq\mu_{\delta_\xi(1)}^{J_2}\left(x-\frac{\varepsilon}{2},x+\frac{\varepsilon}{2}\right)-C_2\varepsilon^M,$$ where, for each $i\in\{1,2\}$, $\mu_{\delta_\xi(1)}^{J_i}$ denotes the spectral measure of $J_i$ associated with the vector $\delta_\xi(1)$.
	\end{lemma}
	
	\begin{proof}
		We split the proof into three parts.
		
		\medskip
		\noindent\textbf{Part 1. Second resolvent identity.}
		\medskip
		
		Let $z\in\mathbb{C}\setminus\mathbb{R}$. Since $R_2(z)$ maps $\ell^2(\mathbb{N},\mathbb{C}^l)$ into $\dom(J_2)$, one has $$R_2(z)\delta_\xi(1)\in\dom(J_2)=\dom(\mathcal{V}_2),$$ where $\mathcal{V}_2$ denotes the diagonal potential operator associated with $J_2$.
		
		Next, we verify that $R_2(z)\delta_\xi(1)$ also belongs to $\dom(J_1)$. Let $$\varsigma_2:=\dist[z,\sigma(J_2)]>0$$ and set $$\theta:=\min\left\{1,\frac{\varsigma_2}{\varrho_2}\right\}>0,$$ where $\varrho_2$ is the constant in the Combes-Thomas estimate for $J_2$. It follows from the Combes-Thomas estimate that, for each $n\in\mathbb{N}$, $$\Vert[R_2(z)\delta_\xi(1)]_n\Vert_{\mathbb{C}^l}=\sup_{\substack{\zeta\in\mathbb{C}^l\\ \Vert\zeta\Vert_{\mathbb{C}^l}=1}}\left|\left\langle\delta_\zeta(n),R_2(z)\delta_\xi(1)\right\rangle_{\ell^2(\mathbb{N},\mathbb{C}^l)}\right|\leq\frac{2}{\varsigma_2}e^{-\theta(n-1)}.$$ Hence, \eqref{GKTA.12V} gives
		\begin{align*}
			\sum_{n>N}\left\Vert(V_n^1-V_n^2)[R_2(z)\delta_\xi(1)]_n\right\Vert_{\mathbb{C}^l}^2
			&\leq A^2\sum_{n>N}n^{2c}\Vert[R_2(z)\delta_\xi(1)]_n\Vert_{\mathbb{C}^l}^2\\
			&\leq\frac{4A^2}{\varsigma_2^2}\sum_{n>N}n^{2c}e^{-2\theta(n-1)}\\
			&<\infty.
		\end{align*}
		
		Since $V_n^1-V_n^2=0$ for $n\leq N$, it follows that $$\{(V_n^1-V_n^2)[R_2(z)\delta_\xi(1)]_n\}_{n\in\mathbb{N}}\in\ell^2(\mathbb{N},\mathbb{C}^l).$$ Moreover, since $R_2(z)\delta_\xi(1)\in\dom(\mathcal{V}_2)$, $$\{V_n^2[R_2(z)\delta_\xi(1)]_n\}_{n\in\mathbb{N}}\in\ell^2(\mathbb{N},\mathbb{C}^l).$$ Therefore, $$V_n^1[R_2(z)\delta_\xi(1)]_n=V_n^2[R_2(z)\delta_\xi(1)]_n+(V_n^1-V_n^2)[R_2(z)\delta_\xi(1)]_n$$ implies $$\{V_n^1[R_2(z)\delta_\xi(1)]_n\}_{n\in\mathbb{N}}\in\ell^2(\mathbb{N},\mathbb{C}^l).$$ Thus, $$R_2(z)\delta_\xi(1)\in\dom(\mathcal{V}_1)=\dom(J_1).$$
		
		Consequently, $$(J_1-z)R_2(z)\delta_\xi(1)=(J_2-z)R_2(z)\delta_\xi(1)+(J_1-J_2)R_2(z)\delta_\xi(1)=\delta_\xi(1)+(J_1-J_2)R_2(z)\delta_\xi(1).$$ By applying $R_1(z)$ to both sides, one has $$R_2(z)\delta_\xi(1)=R_1(z)\delta_\xi(1)+R_1(z)(J_1-J_2)R_2(z)\delta_\xi(1),$$ and hence
		\begin{equation}\label{eq:second-resolvent-identity-delta}
			[R_1(z)-R_2(z)]\delta_\xi(1)=R_1(z)(J_2-J_1)R_2(z)\delta_\xi(1).
		\end{equation}
		Thus, the second resolvent identity is well defined on the vector $\delta_\xi(1)$
		
		\medskip
		\noindent\textbf{Part 2. Evaluating $\left|\langle\delta_\xi(1),R_1(J_1-J_2)R_2\delta_\xi(1)\rangle_{\ell^2(\mathbb{N},\mathbb{C}^l)}\right|$.}
		\medskip
		
		Let $z=u+iv$. Since the Helffer-Sjöstrand formula is Bochner integrable\footnote{See Appendix K in \cite{BernardoTese} for details.}, it follows from \eqref{eq:second-resolvent-identity-delta} that
		\begin{align}\label{f(J)-f(J)}
			&\left|\langle\delta_\xi(1),f_{x,\varepsilon}(J_1)\delta_\xi(1)\rangle_{\ell^2(\mathbb{N},\mathbb{C}^l)}-\langle\delta_\xi(1),f_{x,\varepsilon}(J_2)\delta_\xi(1)\rangle_{\ell^2(\mathbb{N},\mathbb{C}^l)}\right|\nonumber\\
			&\leq\frac{1}{\pi}\bigintsss_{\mathbb{R}^2}\left|\frac{\partial(\widetilde{f}_{x,\varepsilon})_r}{\partial\overline{z}}(z)\right|\left|\langle\delta_\xi(1),R_1(z)(J_2-J_1)R_2(z)\delta_\xi(1)\rangle_{\ell^2(\mathbb{N},\mathbb{C}^l)}\right|dudv.
		\end{align}
		In the next lines, we suppress $z$ in the equations for simplicity. We need to evaluate $$\left|\langle\delta_\xi(1),R_1(J_2-J_1)R_2\delta_\xi(1)\rangle_{\ell^2(\mathbb{N},\mathbb{C}^l)}\right|=\left|\langle\delta_\xi(1),R_1(J_1-J_2)R_2\delta_\xi(1)\rangle_{\ell^2(\mathbb{N},\mathbb{C}^l)}\right|,$$ and this will be done step by step. One has, for each $n\in\mathbb{N}$,
		\begin{equation}\label{(J-J)R}
			\begin{split}
				&\Bigl\{(J_1-J_2)[R_2\delta_\xi(1)]\Bigr\}_n=\Bigl(D^1_{n-1}-D^2_{n-1}\Bigr)[R_2\delta_\xi(1)]_{n-1}\\
				&\hspace{50mm}+\Bigl(V^1_n-V^2_n\Bigr)[R_2\delta_\xi(1)]_n+\Bigl(D^1_n-D^2_n\Bigr)[R_2\delta_\xi(1)]_{n+1}.
			\end{split}
		\end{equation}
		Now we calculate each term of \eqref{(J-J)R}:
		\begin{enumerate}
			\item For each $n\in\mathbb{N}$, one has $$[R_2\delta_\xi(1)]_n=\sum^l_{m=1}\langle\mathbf{e}_{n,m},R_2\delta_\xi(1)\rangle_{\ell^2(\mathbb{N},\mathbb{C}^l)}e_m=\sum^l_{a,m=1}\xi_a\alpha_{n,1,m,a}e_m,$$ where $\xi=\underset{a=1}{\overset{l}{\sum}}\xi_a e_a$ and $\alpha_{n,1,m,a}:=\langle\mathbf{e}_{n,m},R_2\mathbf{e}_{1,a}\rangle_{\ell^2(\mathbb{N},\mathbb{C}^l)}$. Hence, $$R_2\delta_\xi(1)=\sum_{n\geq1}\sum^l_{a,m=1}\xi_a\alpha_{n,1,m,a}\mathbf{e}_{n,m}.$$
			
			\item
			\begin{equation}\label{OI}
				\Bigl(D^1_{n-1}-D^2_{n-1}\Bigr)[R_2\delta_\xi(1)]_{n-1}=\sum^l_{a,m,p=1}\xi_a\alpha_{n-1,1,m,a}\beta_{n-1,p,m}e_p,
			\end{equation}
			where $\beta_{n-1,p,m}=\langle e_p,(D^1_{n-1}-D^2_{n-1})e_m\rangle_{\mathbb{C}^l}$.
			
			\item
			\begin{equation}\label{OI1}
				\Bigl(D^1_n-D^2_n\Bigr)[R_2\delta_\xi(1)]_{n+1}=\sum^l_{a,m,p=1}\xi_a\alpha_{n+1,1,m,a}\beta_{n,p,m}e_p
			\end{equation}
			
			\item
			\begin{equation}\label{OI2}
				\Bigl(V^1_n-V^2_n\Bigr)[R_2\delta_\xi(1)]_n=\sum^l_{a,m,p=1}\xi_a\alpha_{n,1,m,a}\gamma_{n,p,m}e_p,
			\end{equation}
			where $\gamma_{n,p,m}=\langle{e}_{p},(V^1_n-V^2_n){e}_{m}\rangle_{\mathbb{C}^l}$.
		\end{enumerate}
		Now, we calculate the action of $R_1$ on $(J_1-J_2)[R_2\delta_\xi(1)]$: it follows from \eqref{OI} that $$R_1\sum_{n\geq1}\sum^l_{a,m,p=1}\xi_a\alpha_{n-1,1,m,a}\beta_{n-1,p,m}\mathbf{e}_{n,p}=\sum_{b,n\geq1}\sum^l_{a,d,m,p=1}\xi_a\alpha_{n-1,1,m,a}\beta_{n-1,p,m}\vartheta_{b,n,d,p}\mathbf{e}_{b,d},$$ where $\vartheta_{b,n,d,p}=\langle\mathbf{e}_{b,d},R_1\mathbf{e}_{n,p}\rangle_{\ell^2(\mathbb{N},\mathbb{C}^l)}$. It follows from \eqref{OI1} and \eqref{OI2} that $$R_1\sum_{n\geq1}\sum^l_{a,m,p=1}\xi_a\alpha_{n+1,1,m,a}\beta_{n,p,m}\mathbf{e}_{n,p}=\sum_{b,n\geq1}\sum^l_{a,d,m,p=1}\xi_a\alpha_{n+1,1,m,a}\beta_{n,p,m}\vartheta_{b,n,d,p}\mathbf{e}_{b,d}$$ and $$R_1\sum_{n\geq1}\sum^l_{a,m,p=1}\xi_a\alpha_{n,1,m,a}\gamma_{n,p,m}\mathbf{e}_{n,p}=\sum_{b,n\geq1}\sum^l_{a,d,m,p=1}\xi_a\alpha_{n,1,m,a}\gamma_{n,p,m}\vartheta_{b,n,d,p}\mathbf{e}_{b,d},$$ respectively. All these identities are first obtained for finite partial sums and then passed to the limit in $\ell^2(\mathbb{N},\mathbb{C}^l)$, since $R_1(z)$ is bounded. Note that, for the boundary index $n=1$, we adopt the conventions $\alpha_{0,1,m,a}=0$ and $\beta_{0,p,m}=0$, consistently with the Dirichlet boundary condition.
		
		Finally, we are able to estimate $\left|\langle\delta_\xi(1),R_1(J_1-J_2)R_2\delta_\xi(1)\rangle_{\ell^2(\mathbb{N},\mathbb{C}^l)}\right|$; it follows from the triangle inequality applied to the previous relations that
		\begin{align}\label{estimativa1}
			&\left|\left\langle\delta_\xi(1),\sum_{b,n\geq1}\sum^l_{a,d,m,p=1}\xi_a\alpha_{n-1,1,m,a}\beta_{n-1,p,m}\vartheta_{b,n,d,p}\mathbf{e}_{b,d}\right\rangle_{\ell^2(\mathbb{N},\mathbb{C}^l)}\right|\nonumber\\
			&\qquad\qquad\leq\sum_{n\geq1}\sum^l_{a,d,m,p=1}|\alpha_{n-1,1,m,a}|\,|\beta_{n-1,p,m}|\,|\vartheta_{1,n,d,p}|\,|\xi_a|\,|\xi_d|,
		\end{align}
		\begin{align}\label{estimativa2}
			&\left|\left\langle\delta_\xi(1),\sum_{b,n\geq1}\sum^l_{a,d,m,p=1}\xi_a\alpha_{n+1,1,m,a}\beta_{n,p,m}\vartheta_{b,n,d,p}\mathbf{e}_{b,d}\right\rangle_{\ell^2(\mathbb{N},\mathbb{C}^l)}\right|\nonumber\\
			&\qquad\qquad\leq\sum_{n\geq1}\sum^l_{a,d,m,p=1}|\alpha_{n+1,1,m,a}|\,|\beta_{n,p,m}|\,|\vartheta_{1,n,d,p}|\,|\xi_a|\,|\xi_d|,
		\end{align}
		and
		\begin{align}\label{estimativa3}
			&\left|\left\langle\delta_\xi(1),\sum_{b,n\geq1}\sum^l_{a,d,m,p=1}\xi_a\alpha_{n,1,m,a}\gamma_{n,p,m}\vartheta_{b,n,d,p}\mathbf{e}_{b,d}\right\rangle_{\ell^2(\mathbb{N},\mathbb{C}^l)}\right|\nonumber\\
			&\qquad\qquad\leq\sum_{n\geq1}\sum^l_{a,d,m,p=1}|\alpha_{n,1,m,a}|\,|\gamma_{n,p,m}|\,|\vartheta_{1,n,d,p}|\,|\xi_a|\,|\xi_d|.
		\end{align}
		Thus, since $\Vert\xi\Vert_{\mathbb{C}^l}=1$, one has
		\begin{align*}
			&\left|\langle\delta_\xi(1),R_1(J_1-J_2)R_2\delta_\xi(1)\rangle_{\ell^2(\mathbb{N},\mathbb{C}^l)}\right|\\
			&\qquad\qquad\leq\sum_{n\geq1}\sum^l_{a,d,m,p=1}\Bigl(|\alpha_{n-1,1,m,a}|\,|\beta_{n-1,p,m}|\,|\vartheta_{1,n,d,p}|\\
			&\hspace{60mm}+|\alpha_{n,1,m,a}|\,|\gamma_{n,p,m}|\,|\vartheta_{1,n,d,p}|\\
			&\hspace{80mm}+|\alpha_{n+1,1,m,a}|\,|\beta_{n,p,m}|\,|\vartheta_{1,n,d,p}|\Bigr).
		\end{align*}
		
		\medskip
		\noindent\textbf{Part 3. Upper bound to $\left|\langle\delta_\xi(1),R_1(J_1-J_2)R_2\delta_\xi(1)\rangle_{\ell^2(\mathbb{N},\mathbb{C}^l)}\right|$.}
		\medskip
		
		In what follows, set $\varrho:=\max\{\varrho_1,\varrho_2\}$, where $\varrho_i$ is the Combes-Thomas constant associated with $J_i$.
		
		Now, it follows from Proposition \ref{pro:Combes-Thomas}, relation \eqref{GKTA.12V} and Cauchy-Schwarz inequality that for each $a,d,m,p\in\{1,\ldots,l\}$,
		\begin{align*}
			&\sum_{n\geq N+1}\left|\langle\mathbf{e}_{n,m},R_2\mathbf{e}_{1,a}\rangle_{\ell^2(\mathbb{N},\mathbb{C}^l)}\right|\left\Vert V_n^1-V_n^2\right\Vert\left|\langle\mathbf{e}_{1,d},R_1\mathbf{e}_{n,p}\rangle_{\ell^2(\mathbb{N},\mathbb{C}^l)}\right|\\
			&\qquad\qquad\leq2^cAe^2\left(\frac{2}{|v|}\right)^2\int^\infty_Nx^ce^{-2\min\left\{1,\frac{|v|}{\varrho}\right\}x}dx.
		\end{align*}
		and it follows from Proposition \ref{pro:Combes-Thomas}, the boundedness of $D_n$ matrices and Cauchy-Schwarz inequality that for each $a,d,m,p\in\{1,\ldots,l\}$,
		\begin{align*}
			&\sum_{n\geq N+1}\left|\langle\mathbf{e}_{n+1,m},R_2\mathbf{e}_{1,a}\rangle_{\ell^2(\mathbb{N},\mathbb{C}^l)}\right|\left\Vert D_n^1-D_n^2\right\Vert\left|\langle\mathbf{e}_{1,d},R_1\mathbf{e}_{n,p}\rangle_{\ell^2(\mathbb{N},\mathbb{C}^l)}\right|\\
			&\qquad\qquad\leq\sup_{n\geq N+1}\left\Vert D_n^1-D_n^2\right\Vert\left(\frac{2}{|v|}\right)^2\frac{e}{\min\left\{1,\frac{|v|}{\varrho}\right\}^{c+1}}e^{-\min\left\{1,\frac{|v|}{\varrho}\right\}N}.
		\end{align*}
		
		Then, one has
		\begin{align*}
			&\left|\langle\delta_\xi(1),f_{x,\varepsilon}(J_1)\delta_\xi(1)\rangle_{\ell^2(\mathbb{N},\mathbb{C}^l)}-\langle\delta_\xi(1),f_{x,\varepsilon}(J_2)\delta_\xi(1)\rangle_{\ell^2(\mathbb{N},\mathbb{C}^l)}\right|\\
			&\hspace{50mm}\leq C\bigint_{\mathbb{R}^2}\left|\frac{\partial(\widetilde{f}_{x,\varepsilon})_r}{\partial\overline{z}}(u+iv)\right|\frac{e^{-\min\left\{1,\frac{|v|}{\varrho}\right\}N}}{|v|^2\min\left\{1,\frac{|v|}{\varrho}\right\}^{c+1}}dudv.
		\end{align*}
		where $$C:=\frac{4l^4}{\pi}\Bigl(2^cAe^2\Gamma(c+1)+2e\underset{N\in\mathbb{N}}{\sup}\left\Vert D_N^1-D_N^2\right\Vert\Bigr).$$
		
		The remaining estimates follow as in Lemma A.1 of \cite{GKT}; see Section M.2 in \cite{BernardoTese} for the corresponding matrix-valued details. Let $C_{c,+}^\infty(\mathbb{R}):=\{f\in C_c^\infty(\mathbb{R}):f\geq0\}$. To obtain the spectral measure comparison, choose $f\in C_{c,+}^\infty(\mathbb{R})$ such that $0\leq f\leq1$, $f=1$ on $[-1/2,1/2]$, and $\supp(f)\subset(-1,1)$. Then, $$\chi_{(x-\varepsilon/2,x+\varepsilon/2)}(y)\leq f_{x,\varepsilon}(y)\leq\chi_{(x-\varepsilon,x+\varepsilon)}(y).$$ The second assertion follows from the Spectral Theorem, with the factor $(1+|x|)^m$ absorbed into the constant since $x$ belongs to the compact interval $I$.
	\end{proof}
	
	\begin{proposition}[Matrix-valued analogue of Proposition 2.1 in \cite{GKT}]
		Let $J$ be the Jacobi operator of the form \eqref{fabricioSilas2.8} where $V$ satisfies \eqref{GKT2.2}, and let $I$ be a compact interval. Then, there exists a constant $C_1$, and for each $M>0$ and $\sigma>0$, there exists a constant $C_2$ such that for each $\varepsilon\in(0,1)$, each unit vector $\xi\in\mathbb{C}^l$ and each $\lambda\in I$, one has $$\mu_{\delta_\xi(1)}^J(\lambda-\varepsilon,\lambda+\varepsilon)\geq C_1\bigintsss_{\lambda-\frac{\varepsilon}{2}}^{\lambda+\frac{\varepsilon}{2}}\frac{1}{\Vert\Phi(E,N,1)\Vert^2}\,dE-C_2\varepsilon^M,$$ with $N=\lfloor\varepsilon^{-1-\sigma}\rfloor$.
	\end{proposition}
	
	\begin{proof}
		Fix $M>0$ and $\sigma>0$, and choose $\widetilde{\sigma}\in(0,\sigma)$. Set $N=\lfloor\varepsilon^{-(1+\sigma)}\rfloor$. Since $\widetilde{\sigma}<\sigma$, for all sufficiently small $\varepsilon>0$, one has $N>\varepsilon^{-(1+\widetilde{\sigma})}$, and hence $$\varepsilon>N^{-1/(1+\widetilde{\sigma})}.$$ Thus, Lemma \ref{GKT-LemmaA.1} applies with parameter $\widetilde{\sigma}$, $J_1=J$ and $J_2=J^{(\lambda,N)}$.
		
		Since $I$ is compact and the potential satisfies \eqref{GKT2.2}, the constants can be chosen uniformly for $\lambda\in I$. Combining Lemma \ref{GKT-LemmaA.1} with the preceding lower bound for the spectral density of $J^{(\lambda,N)}$, one has
		\begin{align*}
			\mu_{\delta_\xi(1)}^J(\lambda-\varepsilon,\lambda+\varepsilon)
			&\geq\mu_{\delta_\xi(1)}^{J^{(\lambda,N)}}\left(\lambda-\frac{\varepsilon}{2},\lambda+\frac{\varepsilon}{2}\right)-C_2\varepsilon^M\\
			&\geq C_1\bigintsss_{\lambda-\varepsilon/2}^{\lambda+\varepsilon/2}\frac{1}{\Vert\Phi(E,N,1)\Vert^2}\,dE-C_2\varepsilon^M.
		\end{align*}
		Enlarging $C_2$ if necessary extends the estimate to each $\varepsilon\in(0,1)$.
	\end{proof}
	
	\subsection{Dynamical Results}
	
	For a finite positive Borel measure $\mu$ on $\mathbb{R}$, let $$I_\mu(q,\varepsilon):=\int_{\supp(\mu)}\mu(x-\varepsilon,x+\varepsilon)^{q-1}\,d\mu(x),$$ where $q\in(0,1)$ and $\varepsilon>0$. The corresponding generalized dimensions are defined by $$D_\mu^-(q):=\liminf_{\varepsilon\downarrow0}\frac{\log[I_\mu(q,\varepsilon)]}{(q-1)\log(\varepsilon)}\qquad\text{and}\qquad D_\mu^+(q):=\limsup_{\varepsilon\downarrow0}\frac{\log[I_\mu(q,\varepsilon)]}{(q-1)\log(\varepsilon)}.$$
	
	To derive lower bounds on quantum dynamics from estimates on spectral measures, we use the following matrix-valued extension of the dynamical inequality (3.25) in \cite{GKT}, based on the results of \cite{BGT1}. The extension follows by identifying $\ell^2(\mathbb{N},\mathbb{C}^l)$ with $\ell^2(\mathbb{N})$ through the unitary map $U\mathbf{e}_{n,j}=\delta_{l(n-1)+j}$. This identification preserves spectral measures, while the corresponding position moments satisfy $M_p(T)\leq l^p\langle X_\ell^p\rangle(T)$ where $$M_p(T):=\frac{2}{T}\int_0^\infty e^{-2t/T}\sum_{r\in\mathbb{N}}r^p\left|\left\langle\delta_r,e^{-it\widetilde{J}}\widetilde{\psi}\right\rangle_{\ell^2(\mathbb{N})}\right|^2dt$$ with $\widetilde{J}:=UJU^{-1}$ and $\widetilde{\psi}:=Uf(J)\delta_\xi(1)$. Consequently, the scalar-lattice estimate extends to finite internal multiplicity, with the additional factor absorbed into the constant. We state the resulting inequality below.
	
	\begin{proposition}\label{pro:matrix-dynamical-bound}
		Let $J$ be a self-adjoint operator on $\ell^2(\mathbb{N},\mathbb{C}^l)$ and let $f\in C_c^\infty(\mathbb{R})$. For each $\xi\in\mathbb{C}^l$ with $\Vert\xi\Vert_{\mathbb{C}^l}=1$ and each $p>0$, set $q:=(1+p)^{-1}$. Then, there exists a constant $C>0$ such that, for all sufficiently large $T$, $$\langle X_\ell^p\rangle(T)\geq\left[\frac{C}{\log(T)}I_{\mu_{f(J)\delta_\xi(1)}}\left(q,T^{-1}\right)\right]^{1/q}.$$
	\end{proposition}
	
	\begin{proof}
		The result follows from the unitary reindexing described above and the general dynamical inequality (3.25) in \cite{GKT}. See Proposition 2.4 in \cite{BernardoTese} for details.
	\end{proof}
	
	\begin{theorem}[Matrix-valued analogue of Theorem 2.1 in \cite{GKT}]\label{GKT-Theorem2.1}
		Let $J$ be the Jacobi operator of the form \eqref{fabricioSilas2.8} where $V$ satisfies \eqref{GKT2.2}. Let $S\subset\mathbb{R}$ be a bounded measurable set of positive Lebesgue measure. Pick $f\in C_{c,+}^\infty(\mathbb{R})$ with $f=1$ on $S$. Then, for each $q\in(0,1)$ and each $\sigma>0$, there exist constants $C_1>0$ and $C_2$ such that for each $\varepsilon\in(0,1)$ and each $\xi\in\mathbb{C}^l$, with $\Vert\xi\Vert_{\mathbb{C}^l}=1$, $$I_{\mu_{f(J)\delta_\xi(1)}}(q,\varepsilon)\geq C_1\varepsilon^{q-1}\int_S\Vert\Phi(E,N,1)\Vert^{-2q}\,dE-C_2\varepsilon,$$ where $N=\left\lfloor\varepsilon^{-(1+\sigma)}\right\rfloor$. As a consequence, for each $p>0$, there exist constants $C,C_3>0$ such that, for each $T\geq2$,
		\begin{equation}\label{GKT2.14}
			\langle X_\ell^p\rangle(T)\geq CT^p\left[\frac{1}{\log(T)}\int_S\Vert\Phi(E,N,1)\Vert^{-\frac{2}{1+p}}\,dE\right]^{1+p}-C_3,
		\end{equation}
		where $N=\lfloor T^{1+\sigma}\rfloor$.
	\end{theorem}
	
	\begin{proof}
		The transport-integral estimate follows from the preceding spectral measure bound by the argument of Theorem 2.1 in \cite{GKT}. The moment estimate then follows from Proposition \ref{pro:matrix-dynamical-bound}.
	\end{proof}
	
	Let $S\subset\mathbb{R}$ be a Borel set satisfying $\mu(S)>0$, and let $f$ be a real-valued measurable function. Suppose that the essential infimum of $f$ over $S$ is finite, and denote it by $f_S:=\mu\text{-}\underset{E\in S}{\essinf}f(E)$. This quantity is characterized by the following two properties:
	\begin{enumerate}
		\item The inequality $f(E)\geq f_S$ holds for $\mu$-almost every $E\in S$.
		
		\item For every $\nu>0$, the set $S_\nu:=\{E\in S:f(E)<f_S+\nu\}$ has strictly positive $\mu$-measure.
	\end{enumerate}
	Moreover, define by
	\begin{equation}\label{eq:gamma(E)}
		\gamma(E):=\limsup_{N\to\infty}\frac{\log\bigl(\Vert\Phi(E,N,1)\Vert\bigr)}{\log(N)}\in[0,+\infty].
	\end{equation}
	and
	\begin{equation}\label{eq:gamma_S}
		\gamma_S:=\Leb\underset{E\in S}{\essinf}\,\gamma(E)<\infty.
	\end{equation}
	
	\begin{theorem}[Matrix-valued analogue of Theorem 2.2 in \cite{GKT}]\label{GKT-Theorem2.2}
		Let $J$ be the Jacobi operator of the form \eqref{fabricioSilas2.8} where $V$ satisfies \eqref{GKT2.2} and, for each $E\in\mathbb{R}$, let $\gamma(E)$ be of the form \eqref{eq:gamma(E)}. Let $S\subset\mathbb{R}$ be a bounded measurable set of positive Lebesgue measure and let $\gamma_S$ be of the form \eqref{eq:gamma_S}. Then, for each $f\in C_{c,+}^\infty(\mathbb{R})$ with $f=1$ on $S$, each $\xi\in\mathbb{C}^l$ with $\Vert\xi\Vert_{\mathbb{C}^l}=1$ and each $p>0$, one has
		\begin{equation}\label{GKT2.17}
			D_{\mu_{f(J)\delta_\xi(1)}}^-\left(\frac{1}{1+p}\right)\geq1-\frac{2\gamma_S}{p}.
		\end{equation}
		
		For the Laplace $p$-moment $\langle X_\ell^p\rangle(T)$ itself, for each $\nu>0$, there exist constants $C_1,C_2$ such that, for all sufficiently large $T$,
		\begin{equation}\label{GKT2.18}
			\langle X_\ell^p\rangle(T)\geq C_1T^{p-2\gamma_S-\nu}-C_2.
		\end{equation}
		It follows that if $\overline{\gamma}(E):=\underset{\delta>0}{\sup}\,\gamma_{[E-\delta,E+\delta]}<\infty$, then for each $p>0$,
		\begin{equation}\label{GKT2.19}
			\beta_\ell^-(p,E)\geq1-\frac{2\overline{\gamma}(E)}{p},\quad\text{and thus}\quad\beta_\ell^-(\infty,E)=1.
		\end{equation}
		(Note that if $\gamma(E)$ is continuous at $E$, then $\overline{\gamma}(E)=\gamma(E)$.)
	\end{theorem}
	
	\begin{proof}
		The proof follows the argument of Theorem 2.2 in \cite{GKT}, using Theorem \ref{GKT-Theorem2.1}.
	\end{proof}
	
	\begin{theorem}[Matrix-valued analogue of Theorem 2.3 in \cite{GKT}]\label{GKT-Theorem2.3}
		Let $J$ be the Jacobi operator of the form \eqref{fabricioSilas2.8} where $V$ satisfies \eqref{GKT2.2}. For a given increasing sequence $\{N_i\}_{i\geq1}\subset\mathbb{N}$ such that $\underset{i\to\infty}{\lim}\,N_i=+\infty$, one defines for $E\in\mathbb{R}$ the following measurable function taking values in $[0,+\infty]$ $$\gamma^{(N_i)}(E):=\limsup_{i\to\infty}\frac{\log\bigl(\Vert\Phi(E,N_i,1)\Vert\bigr)}{\log(N_i)}.$$ Let $S\subset\mathbb{R}$ be a bounded measurable set of positive Lebesgue measure such that $$\gamma_S^{(N_i)}:=\textnormal{Leb-}\underset{E\in S}{\essinf}\,\gamma^{(N_i)}(E)<\infty.$$ Then, for each $f\in C_{c,+}^\infty(\mathbb{R})$ with $f=1$ on $S$, each $\xi\in\mathbb{C}^l$ with $\Vert\xi\Vert_{\mathbb{C}^l}=1$ and each $p>0$, one has $$D_{\mu_{f(J)\delta_\xi(1)}}^+\left(\frac{1}{1+p}\right)\geq1-\frac{2\gamma_S^{(N_i)}}{p}.$$
		
		For the moment $\langle X_\ell^p\rangle(T_i)$ itself, for each $\nu>0$, there exists a sequence $\{T_i\}_{i\geq1}$, with $T_i\to\infty$, and positive constants $C_1$ and $C_2$ such that, for all sufficiently large $i$, one has $$\langle X_\ell^p\rangle(T_i)\geq C_1T_i^{p-2\gamma_S^{(N_i)}-\nu}-C_2.$$ It follows that if $\overline{\gamma}^{(N_i)}(E):=\underset{\delta>0}{\sup}\,\gamma_{[E-\delta,E+\delta]}^{(N_i)}<\infty$, then for each $p>0$, $$\beta_\ell^+(p,E)\geq1-\frac{2\overline{\gamma}^{(N_i)}(E)}{p},\quad\text{and thus}\quad\beta_\ell^+(\infty,E)=1.$$
	\end{theorem}
	
	\begin{proof}
		The proof follows the argument of Theorem 2.3 in \cite{GKT}, using Theorem \ref{GKT-Theorem2.1}.
	\end{proof}
	
	\section{Application: sparse operators}
	
	In this section, we present two applications of the results established in this paper, namely, we present lower bound for the quantum dynamics of sparse operators.
	
	\subsection{Essential Spectrum of Sparse Operators}
	
	Firstly, we show that $[-2,2]\subset\sigma_{\ess}(J)$, where $\sigma_{\ess}(J)$ is the essential spectrum of the matrix-valued Jacobi operator given by \eqref{fabricioSilas2.8}. In particular, the result holds for both bounded and unbounded Jacobi operators.
	
	\begin{theorem}
		Let $J$ be the self-adjoint matrix-valued Jacobi operator, either bounded or unbounded, defined by $$(J\mathbf{u})_n:=\begin{cases}\mathscr{V}_1\mathbf{u}_1+\mathscr{D}_1\mathbf{u}_2,\qquad &n=1,\\ \mathscr{D}_{n-1}\mathbf{u}_{n-1}+\mathscr{V}_n\mathbf{u}_n+\mathscr{D}_n\mathbf{u}_{n+1},\qquad &n\geq2,\end{cases}$$ where $$\mathscr{D}_n:=\begin{cases}\mathds{1}_{l\times l},& n\notin\{\mathscr{P}_r\}_{r\geq1},\\ D_n,& n\in\{\mathscr{P}_r\}_{r\geq1},\end{cases}\qquad\mathscr{V}_n:=\begin{cases}\mathds{O}_{l\times l},& n\notin\{\mathscr{S}_r\}_{r\geq1},\\ V_n,& n\in\{\mathscr{S}_r\}_{r\geq1}.\end{cases}$$
		
		Assume that the set of perturbation sites $$\{\mathscr{M}_r\}_{r\geq1}:=\{\mathscr{P}_r\}_{r\geq1}\cup\{\mathscr{S}_r\}_{r\geq1}$$ is infinite, and if $$\mathscr{M}_1<\mathscr{M}_2<\mathscr{M}_3<\cdots,$$ is its increasing rearrangement, assume that
		\begin{equation}\label{eq:gaps-to-infinity-clean}
			\lim_{r\to\infty}(\mathscr{M}_{r+1}-\mathscr{M}_r)=\infty.
		\end{equation}
		
		Then, $$[-2,2]\subset\sigma_{\ess}(J).$$
	\end{theorem}
	
	\begin{proof}
		Fix $\lambda\in[-2,2]$ and choose $\theta\in[0,\pi]$ such that $\lambda=2\cos(\theta)$. For each $r\in\mathbb{N}$, set $$I_r:=\{\mathscr{M}_r+2,\ldots,\mathscr{M}_{r+1}-1\}.$$ It follows from \eqref{eq:gaps-to-infinity-clean} that
		\begin{equation}\label{eq:Lr-to-infinity-clean}
			\lim_{r\to\infty}|I_r|=\infty.
		\end{equation}
		Since the sites $\mathscr{M}_r$ and $\mathscr{M}_{r+1}$ are consecutive perturbation sites, the coefficients satisfy $$\mathscr{D}_{n-1}=\mathscr{D}_n=\mathds{1}_{l\times l},\qquad\mathscr{V}_n=\mathds{O}_{l\times l},\qquad n\in I_r.$$ Consequently,
		\begin{equation}\label{eq:J-free-on-gap-clean}
			(J\mathbf{u})_n=\mathbf{u}_{n-1}+\mathbf{u}_{n+1},\qquad n\in I_r.
		\end{equation}
		
		Let $\zeta\in\mathbb{C}^l$ be a unit vector and set $$a_r:=\mathscr{M}_r+2,\qquad b_r:=\mathscr{M}_{r+1}-1.$$ For all sufficiently large $r$, define $\mathbf{u}^{(r)}$ by $$\mathbf{u}^{(r)}_n:=\begin{cases}|I_r|^{-1/2}e^{i(n-a_r)\theta}\zeta, & n\in I_r, \\ 0, & n\notin I_r.\end{cases}$$ Since $\mathbf{u}^{(r)}$ has finite support, it belongs to $\dom(J)$, including when $J$ is unbounded. Moreover, $$\left\Vert\mathbf{u}^{(r)}\right\Vert_{\ell^2(\mathbb{N},\mathbb{C}^l)}^2=\frac{1}{|I_r|}\sum_{n\in I_r}\Vert\zeta\Vert_{\mathbb{C}^l}^2=1.$$ Since $a_r\to\infty$ and the supports of $\mathbf{u}^{(r)}$ are contained in $\{n\in\mathbb{N}:n\geq a_r\}$, for each $\mathbf{v}\in\ell^2(\mathbb{N},\mathbb{C}^l)$, the Cauchy-Schwarz inequality gives $$\left|\left\langle\mathbf{u}^{(r)},\mathbf{v}\right\rangle_{\ell^2(\mathbb{N},\mathbb{C}^l)}\right|\leq\left(\sum_{n\geq a_r}\Vert\mathbf{v}_n\Vert_{\mathbb{C}^l}^2\right)^{1/2}\longrightarrow0.$$ Hence, $$\text{w}-\lim_{r\to\infty}\mathbf{u}^{(r)}=0.$$
		
		It remains to verify that $\Vert(J-\lambda)\mathbf{u}^{(r)}\Vert_{\ell^2(\mathbb{N},\mathbb{C}^l)}\to0$. Since $$e^{-i\theta}+e^{i\theta}=2\cos\theta=\lambda,$$ the free recurrence implies $$\bigl[(J-\lambda)\mathbf{u}^{(r)}\bigr]_n=0,\qquad a_r<n<b_r.$$ Outside $I_r$, the residual vanishes except possibly at $a_r-1$ and $b_r+1$. Since $\mathbf{u}^{(r)}$ vanishes outside $I_r$ and satisfies the free eigenvalue equation at each interior site, the vector $(J-\lambda)\mathbf{u}^{(r)}$ is supported on $\{a_r-1,a_r,b_r,b_r+1\}$. Moreover, since $\mathscr{D}_{a_r-1}=\mathscr{D}_{b_r}=\mathds{1}_{l\times l}$, a direct computation gives, for all sufficiently large $r$, $$\bigl[(J-\lambda)\mathbf{u}^{(r)}\bigr]_n=\frac{1}{\sqrt{|I_r|}}\begin{cases}\zeta, & n=a_r-1, \\ -e^{-i\theta}\zeta, & n=a_r, \\ -e^{i|I_r|\theta}\zeta, & n=b_r, \\ e^{i(|I_r|-1)\theta}\zeta, & n=b_r+1, \\ 0, & \text{otherwise}.\end{cases}$$ Therefore, $$\left\Vert(J-\lambda)\mathbf{u}^{(r)}\right\Vert_{\ell^2(\mathbb{N},\mathbb{C}^l)}^2=\frac{4}{|I_r|}\longrightarrow0.$$
		
		Thus, for each $\lambda\in[-2,2]$, the sequence $\{\mathbf{u}^{(r)}\}$ is a Weyl sequence for $J$ at $\lambda$. By Weyl's criterion for the essential spectrum, $$[-2,2]\subset\sigma_{\ess}(J).$$
	\end{proof}
	
	\subsection{Sparse Operators}
	
	Consider the self-adjoint Dirichlet realization operator with sparsity
	\begin{equation}\label{eq:Jacobi_Sparse}
		(J\mathbf{u})_n:=\mathscr{D}_{n-1}\mathbf{u}_{n-1}+\mathscr{V}_n\mathbf{u}_n+\mathscr{D}_n\mathbf{u}_{n+1},
	\end{equation}
	where $$\mathscr{D}_n:=\begin{cases}\mathds{1}_{l\times l},&\text{if}\quad n\notin\{\mathscr{P}_r\}_{r\geq1},\\ D_n,&\text{if}\quad n\in\{\mathscr{P}_r\}_{r\geq1},\end{cases}$$ and $$\mathscr{V}_n:=\begin{cases}\mathds{O}_{l\times l},&\text{if}\quad n\notin\{\mathscr{S}_r\}_{r\geq1},\\ V_n,&\text{if}\quad n\in\{\mathscr{S}_r\}_{r\geq1},\end{cases}$$ where $\{\mathscr{P}_r\}_{r\geq1}$ and $\{\mathscr{S}_r\}_{r\geq1}$ are strictly increasing sequences of positive integers denoting the sparse sites and $\{D_n\}_{n\in\mathbb{N}}$ and $\{V_n\}_{n\in\mathbb{N}}$ are sequences of self-adjoint matrices such that, for each $n\in\mathbb{N}$, $D_n$ is nonsingular and satisfies \eqref{eq:Dn_condition}. Assume that $$\{\mathscr{P}_r\}\cap\{\mathscr{S}_r\}=\emptyset.$$
	
	Set $\{\mathscr{M}_r\}_{r\geq1}:=\{\mathscr{P}_r\}_{r\geq1}\cup\{\mathscr{S}_r\}_{r\geq1}$, and order the indices of elements of $\{\mathscr{M}_r\}_{r\geq1}$ according to the ordering of the natural numbers. In order to illustrate, consider that $\{\mathscr{P}\}=\{2,7,23,112,1000,\ldots\}$ and $\{\mathscr{S}\}=\{12,19,44,450,\ldots\}$. Then, $$\{\mathscr{M}\}=\{2,7,12,19,23,44,112,450,1000,\ldots\}.$$ For $n=120$, one has $\mathscr{P}_4\leq n<\mathscr{P}_5$ and $\mathscr{S}_3\leq n<\mathscr{S}_4$, hence $\mathscr{M}_7\leq n<\mathscr{M}_8$.
	
	Assume that $$\mathscr{P}_r\geq\left(\frac{1}{\theta_1}\right)^r\qquad\text{and}\qquad\mathscr{S}_r\geq\left(\frac{1}{\theta_2}\right)^r,$$ where $\theta_1,\theta_2\in(0,1)$.
	
	\subsubsection{Case 1: bounded operator.}
	
	In sites of sparsity, i.e., when $n\in\{\mathscr{P}_r\}_{r\geq1}$ or $n\in\{\mathscr{S}_r\}_{r\geq1}$, the transfer matrix reads as $$T(E,n)=\begin{bmatrix}ED_n^{-1} & -D_n^{-1}\\ D_n & \mathds{O}_{l\times l}\end{bmatrix}\qquad\text{or}\qquad T(E,n)=\begin{bmatrix}E\mathds{1}_{l\times l}-V_n & -\mathds{1}_{l\times l}\\ \mathds{1}_{l\times l} & \mathds{O}_{l\times l}\end{bmatrix}.$$ Then, one has $$\Vert T(E,\mathscr{P}_r)\Vert\leq a(E)\qquad\text{and}\qquad\Vert T(E,\mathscr{S}_r)\Vert\leq d(E),$$ where $$a(E):=\sup_{n\in\mathbb{N}}\sqrt{\Vert D_n\Vert^2+(E^2+1)\Vert D_n^{-1}\Vert^2}\qquad\text{and}\qquad d(E):=\sup_{n\in\mathbb{N}}\sqrt{(|E|+\Vert V_n\Vert)^2+2}.$$
	
	Now, if $1\leq m<\mathscr{M}_1$, then there are no sparse sites up to $m$, and hence $\Phi(E,m,1)=A_0(E)^m$. Therefore, $\Vert\Phi(E,m,1)\Vert\leq C(E)$. We may thus assume that $m\geq\mathscr{M}_1$. Let $p,q\in\mathbb{N}\cup\{0\}$ be such that $\mathscr{P}_p\leq m<\mathscr{P}_{p+1}$ and $\mathscr{S}_q\leq m<\mathscr{S}_{q+1}$ (set $\mathscr{P}_0=\mathscr{S}_0:=1$). Recall that $\{\mathscr{M}_r\}_{r\geq1}=\{\mathscr{P}_r\}_{r\geq1}\cup\{\mathscr{S}_r\}_{r\geq1}$ (the indices of elements of $\mathscr{M}$ are ordered according to the ordering of the natural numbers), so $\mathscr{M}_{p+q}\leq m<\mathscr{M}_{p+q+1}$. Set $r:=p+q$.
	
	By construction, the sites $\mathscr{M}_1,\ldots,\mathscr{M}_r$ are exactly the sparse sites up to $m$. Between two consecutive sparse sites, all one-site matrices are equal to the free matrix $A_0(E)$. Therefore, the transfer matrix $\Phi(E,m,1)$ admits a factorization of the form $$\Phi(E,m,1)=F_{r+1}(E)B_r(E)\,F_r(E)\cdots B_1(E)\,F_1(E),$$ where each $F_j(E)$ is a power of $A_0(E)$ and each $B_j(E)$ is one of the matrices $T(E,\mathscr{M}_j)$. Since, for each $E\in(-2,2)$, $A_0(E)$ is similar to a rotation it follows that, for each $b\in\mathbb{N}\cup\{0\}$, $$A_0(E)^b=U_E\mathcal{R}(\theta_E)^bU_E^{-1}.$$ Set $$C(E):=\max\left\{1,\Vert U_E\Vert\,\Vert U_E^{-1}\Vert\right\}.$$ Since $\Vert\mathcal{R}(\theta_E)^b\Vert=1$, it follows that $$\Vert A_0(E)^b\Vert\leq C(E)$$ for each $E\in(-2,2)$ and each $b\geq0$. Moreover, $U_E$ may be chosen continuously in $E\in(-2,2)$, and therefore $C(E)$ is continuous on $(-2,2)$. In particular, for each compact interval $I\Subset(-2,2)$, one has $$M_I:=\sup_{E\in I}C(E)<\infty,$$ and hence $$\sup_{E\in I}\sup_{b\geq0}\Vert A_0(E)^b\Vert\leq M_I,$$ which is precisely \eqref{GKT3.6}. Therefore, $$\Vert\Phi(E,m,1)\Vert\leq a(E)^pd(E)^qC(E)^{p+q+1}\leq C(E)[C(E)a(E)]^p[C(E)d(E)]^q.$$
	
	For $[C(E)a(E)]^p$, one has
	\begin{align*}
		[C(E)a(E)]^p
		&=\exp\!\left(\frac{p\ln\bigl[C(E)a(E)\bigr]\ln(1/\theta_1)}{\ln(1/\theta_1)}\right)=\exp\left(p\varpi(E)\ln(1/\theta_1)\right)\\
		&\leq\exp\bigl[\varpi(E)\ln\left(\mathscr{P}_p\right)\bigr]=\exp\Bigl\{\ln\left[(\mathscr{P}_p)^{\varpi(E)}\right]\Bigr\}=\mathscr{P}_p^{\varpi(E)},
	\end{align*}
	where
	\begin{equation}\label{GKT5.13-1}
		\varpi(E)=\frac{\ln\bigl[C(E)a(E)\bigr]}{\ln(1/\theta_1)}>0
	\end{equation}
	and for $[C(E)d(E)]^q$, it follows that $$[C(E)d(E)]^q\leq\mathscr{S}_q^{\tau(E)},$$ where
	\begin{equation}\label{GKT5.13-2}
		\tau(E)=\frac{\ln\bigl[C(E)d(E)\bigr]}{\ln(1/\theta_2)}>0.
	\end{equation}
	Therefore, for each $m\in\mathbb{N}$, one gets
	\begin{equation}\label{GKT5.12}
		\Vert\Phi(E,m,1)\Vert\leq C(E)\mathscr{P}_p^{\varpi(E)}\mathscr{S}_q^{\tau(E)}\leq C(E)m^{\varpi(E)+\tau(E)}.
	\end{equation}
	
	\begin{theorem}[Matrix-valued analogue of Theorem 5.3 in \cite{GKT}]
		Let $J$ be the sparse Jacobi operator of the form \eqref{eq:Jacobi_Sparse} such that $$\sup_{n\in\mathbb{N}}(\Vert D_n\Vert+\Vert D_n^{-1}\Vert+\Vert V_n\Vert)<\infty.$$ Let $\{\mathscr{P}_r\}_{r\geq1}$ and $\{\mathscr{S}_r\}_{r\geq1}$ be sequences of positive integers such that $\mathscr{P}_r\geq\theta_1^{-r}$ and $\mathscr{S}_r\geq\theta_2^{-r}$, with $\theta_1,\theta_2\in(0,1)$. For each $E\in(-2,2)$ and each $p>0$, the following holds: $$\beta_\ell^-(p,E)\geq1-\frac{2[\varpi(E)+\tau(E)]}{p}\qquad\text{and}\qquad\beta_\ell^-(\infty,E)=1,$$ where $\varpi(E)$ is of the form \eqref{GKT5.13-1} and $\tau(E)$ is of the form \eqref{GKT5.13-2}.
	\end{theorem}
	
	\begin{proof}
		Since $C(E)$, $a(E)$, and $d(E)$ are continuous and strictly positive on $(-2,2)$, it follows that $\varpi(E)$ and $\tau(E)$ are continuous on $(-2,2)$. The result follows immediately from \eqref{GKT5.12}, Theorem \ref{GKT-Theorem2.2} and the continuity of $\varpi(E)$ and $\tau(E)$ in $(-2,2)$.
	\end{proof}
	
	\subsubsection{Case 2: possibly unbounded potentials}
	
	\begin{lemma}\label{lem:transfer_estimate_mr}
		Let $J$ be the sparse Jacobi operator of the form \eqref{eq:Jacobi_Sparse} and assume that $$\sup_{n\in\mathbb{N}}(\Vert D_n\Vert+\Vert D_n^{-1}\Vert)<\infty.$$
		
		Let $$\{\mathscr{M}_r\}_{r\geq1}:=\{\mathscr{P}_r\}_{r\geq1}\cup\{\mathscr{S}_r\}_{r\geq1}$$ be such that $\mathscr{M}_1<\mathscr{M}_2<\mathscr{M}_3<\cdots$ is its increasing rearrangement.
		
		Fix a compact interval $I\subset(-2,2)$. Then, there exists a constant $C_I\geq1$ such that for each $E\in I$ and each $r\in\mathbb{N}$, $$\Vert\Phi(E,\mathscr{M}_r,1)\Vert\leq C_I^r\prod_{n\leq\mathscr{M}_r}(1+\Vert\mathscr{V}_n\Vert).$$
	\end{lemma}
	
	\begin{proof}
		Since $$A_0(E)=\begin{bmatrix} E & -1 \\ 1 & 0\end{bmatrix}\otimes\mathds{1}_{l\times l}$$ and $I\Subset(-2,2)$, it follows from \eqref{GKT3.6} that there exists $M_I\geq1$ such that $$\sup_{E\in I}\sup_{b\geq0}\Vert A_0(E)^b\Vert\leq M_I.$$
		
		Moreover, the uniform boundedness of $\Vert D_n\Vert+\Vert D_n^{-1}\Vert$ and the disjointness of the sparse sites imply that there exists $B_I\geq1$ such that $$\sup_{E\in I}\Vert T(E,n)\Vert\leq B_I(1+\Vert\mathscr{V}_n\Vert),\qquad n\in\{\mathscr{M}_r\}_{r\geq1}.$$ Namely, at sites $n\in\{\mathscr{P}_r\}_{r\geq1}$ one has $\mathscr{V}_n=0$, whereas at sites $n\in\{\mathscr{S}_r\}_{r\geq1}$ one has $\mathscr{D}_n=\mathds{1}_{l\times l}$.
		
		Since the transfer matrices between consecutive sparse sites are powers of $A_0(E)$, the transfer matrix admits the factorization $$\Phi(E,\mathscr{M}_r,1)=B_r(E)F_r(E)\cdots B_1(E)F_1(E),$$ where $B_j(E)=T(E,\mathscr{M}_j)$ and each $F_j(E)$ is a nonnegative integer power of $A_0(E)$.
		
		Consequently,
		\begin{align*}
			\Vert\Phi(E,\mathscr{M}_r,1)\Vert
			&\leq M_I^r\prod_{j=1}^r\Vert B_j(E)\Vert\\
			&\leq(M_IB_I)^r\prod_{j=1}^r(1+\Vert\mathscr{V}_{\mathscr{M}_j}\Vert)\\
			&=(M_IB_I)^r\prod_{n\leq\mathscr{M}_r}(1+\Vert\mathscr{V}_n\Vert).
		\end{align*}
		The conclusion follows by setting $C_I:=M_IB_I$.
	\end{proof}
	
	\begin{theorem}[Matrix-valued analogue of the dynamical part of Theorem 5.4 in \cite{GKT}]
		Let $J$ be the sparse Jacobi operator of the form \eqref{eq:Jacobi_Sparse}. Let $\{\mathscr{P}_r\}_{r\geq1}$ and $\{\mathscr{S}_r\}_{r\geq1}$ be sequences of positive integers such that $\mathscr{P}_r\geq\theta_1^{-r}$ and $\mathscr{S}_r\geq\theta_2^{-r}$, with $\theta_1,\theta_2\in(0,1)$, let $\mathscr{M}_1<\mathscr{M}_2<\cdots$ be the increasing enumeration of $$\{\mathscr{M}_r\}_{r\geq1}:=\{\mathscr{P}_r\}_{r\geq1}\cup\{\mathscr{S}_r\}_{r\geq1},$$ and let $I\subset(-2,2)$ be a compact interval of positive Lebesgue measure.
		
		Assume that $$\sup_{n\in\mathbb{N}}\left(\left\Vert D_n\right\Vert+\left\Vert D_n^{-1}\right\Vert\right)<\infty,$$ and that $$L:=\limsup_{N\to\infty}\frac{1}{N}\sum_{r=1}^N\log(1+\Vert\mathscr{V}_{\mathscr{S}_r}\Vert)<\infty.$$
		
		Fix $C_I\geq1$ satisfying the estimate in Lemma \ref{lem:transfer_estimate_mr}. Set
		\begin{equation}\label{eq:kappa-a}
			\kappa:=\frac{1}{\log(1/\theta_1)}+\frac{1}{\log(1/\theta_2)}\quad\text{and}\quad a:=\kappa\log(C_I)+\frac{L}{\log(1/\theta_2)}.
		\end{equation}
		
		Then the following assertions hold:
		
		\begin{enumerate}
			\item For each $\eta>0$ there exists a constant $C_1>0$ such that, for each sufficiently large $r\in\mathbb{N}$,
			\begin{equation}\label{eq:global_poly_bound_mn}
				\sup_{E\in I}\Vert\Phi(E,\mathscr{M}_r,1)\Vert\leq C_1\mathscr{M}_r^{a+\eta}.
			\end{equation}
			
			\item Let $f\in C_{c,+}^\infty(\mathbb{R})$ be such that $f=1$ on $I$. Then, for each $p>0$ and each $\nu>0$, there exist a sequence $T_i\to\infty$ and positive constants $C_2,C_3$ such that
			\begin{equation}\label{eq:principal_moment_bound_mn}
				\langle X_\ell^p\rangle(T_i)\geq C_2T_i^{p-2a-\nu}-C_3.
			\end{equation}
			Moreover, for each $p>0$, one has
			\begin{equation}\label{eq:principal_transport_bound_mn}
				\beta_\ell^+(p,E)\geq1-\frac{2a}{p},\qquad E\in I.
			\end{equation}
			In particular,
			\begin{equation}\label{eq:principal_fast_part_mn}
				\beta_\ell^+(\infty,E)=1,\qquad E\in I.
			\end{equation}
		\end{enumerate}
	\end{theorem}
	
	\begin{proof}
		Set $$b_j:=\log(1/\theta_j)>0,\qquad j=1,2.$$ By the sparsity assumptions, the numbers of sites in the two sequences up to $x\geq1$ satisfy $$N_{\mathscr{P}}(x)\leq\frac{\log(x)}{b_1},\qquad N_{\mathscr{S}}(x)\leq\frac{\log(x)}{b_2}.$$ Since the sequences are disjoint, it follows that $$r=N_{\mathscr{P}}(\mathscr{M}_r)+N_{\mathscr{S}}(\mathscr{M}_r)\leq\kappa\log\mathscr{M}_r.$$ Consequently,
		\begin{equation}\label{eq:CI_n_bound_mn}
			C_I^r\leq\mathscr{M}_r^{\kappa\log(C_I)}.
		\end{equation}
		
		Now fix $\eta>0$. By the definition of $L$, for all sufficiently large $N$, $$\sum_{j=1}^N\log(1+\Vert\mathscr{V}_{\mathscr{S}_j}\Vert)\leq(L+\eta b_2)N.$$ Combining this estimate with $N_{\mathscr{S}}(x)\leq\log(x)/b_2$, and absorbing finitely many initial terms into a constant, we obtain
		\begin{equation}\label{eq:product_poly_bound_mn}
			\prod_{n\leq x}(1+\Vert\mathscr{V}_n\Vert)\leq C_\eta x^{L/b_2+\eta},\qquad x\geq1.
		\end{equation}
		
		Therefore, Lemma \ref{lem:transfer_estimate_mr} and \eqref{eq:CI_n_bound_mn} yield
		\begin{align*}
			\sup_{E\in I}
			\Vert\Phi(E,\mathscr{M}_r,1)\Vert
			&\leq C_I^r\prod_{n\leq\mathscr{M}_r}(1+\Vert\mathscr{V}_n\Vert)\\
			&\leq C_\eta\mathscr{M}_r^{\kappa\log(C_I)+L/b_2+\eta}\\
			&=C_\eta\mathscr{M}_r^{a+\eta}.
		\end{align*}
		This proves \eqref{eq:global_poly_bound_mn}.
		
		Moreover, \eqref{eq:product_poly_bound_mn} implies $$1+\Vert\mathscr{V}_n\Vert\leq\prod_{k\leq n}(1+\Vert\mathscr{V}_k\Vert)\leq C_\eta n^{L/b_2+\eta}.$$ Hence, the polynomial growth condition \eqref{GKT2.2} required in Theorem \ref{GKT-Theorem2.3} is satisfied.
		
		Set $N_i:=\mathscr{M}_i$. By \eqref{eq:global_poly_bound_mn}, for each $E\in I$, $$\gamma^{(N_i)}(E)=\limsup_{i\to\infty}\frac{\log\bigl(\Vert\Phi(E,N_i,1)\Vert\bigr)}{\log(N_i)}\leq a.$$ In particular, $\gamma_I^{(N_i)}\leq a$.
		
		Applying Theorem \ref{GKT-Theorem2.3} gives, for every $\nu>0$, a sequence $T_i\to\infty$ and positive constants $C_2,C_3$ such that $$\langle X_\ell^p\rangle(T_i)\geq C_2T_i^{p-2a-\nu}-C_3.$$
		
		Furthermore, for each $E\in I$ and each $\delta>0$, the set $I\cap[E-\delta,E+\delta]$ has positive Lebesgue measure. Since $\gamma^{(N_i)}(E')\leq a$ for each $E'\in I$, one obtains $$\overline{\gamma}^{(N_i)}(E)\leq a.$$ Thus, Theorem \ref{GKT-Theorem2.3} also implies, for each $E\in I$, $$\beta_\ell^+(p,E)\geq1-\frac{2a}{p},\qquad\beta_\ell^+(\infty,E)=1.$$
	\end{proof}
	
	\cleardoublepage
	\phantomsection
	\addcontentsline{toc}{section}{Bibliography}
	\bibliographystyle{unsrt}
	\bibliography{Bibliografia}
	
\end{document}